\pdfoutput=1
\documentclass[11pt,a4paper]{article}
\usepackage[margin=24mm,top=25mm,bottom=26mm,headheight=14pt]{geometry}
\usepackage[T1]{fontenc}
\usepackage{lmodern}
\usepackage{amsmath,amssymb,amsthm,mathtools,booktabs,microtype,enumitem}
\usepackage{xcolor,fancyhdr,tikz}
\definecolor{blueblack}{RGB}{22,61,83}
\definecolor{sea}{RGB}{29,114,114}
\definecolor{rust}{RGB}{151,69,32}
\usepackage[colorlinks=true,urlcolor=blueblack,linkcolor=blueblack,citecolor=blueblack,bookmarksnumbered=true]{hyperref}
\usepackage{xurl}
\setlist{itemsep=1pt,topsep=4pt}
\allowdisplaybreaks[2]
\newtheorem{theorem}{Theorem}
\newtheorem{proposition}[theorem]{Proposition}
\newtheorem{lemma}[theorem]{Lemma}

\theoremstyle{remark}

\newcommand{\Pp}{\mathbb P}
\newcommand{\dd}{\,\mathrm d}
\newcommand{\1}{\mathbf 1}

\newcommand{\pay}{\operatorname{pay}}

\numberwithin{equation}{section}
\hypersetup{pdftitle={The exact optimum for 2-coloring cycles in one round},pdfauthor={Paris Moschovakos},pdfsubject={Distributed computing},pdfkeywords={distributed graph coloring, one-round algorithms, de Bruijn graphs, directed cuts}}

\title{The exact optimum for 2-coloring cycles in one round}
\author{Paris Moschovakos\\\small CERN, Geneva, Switzerland\\\small\texttt{paris.moschovakos@cern.ch}\\\small ORCID \href{https://orcid.org/0000-0001-6993-9698}{0000-0001-6993-9698}}
\date{}

\begin{document}
\maketitle

\begin{abstract}
Each node of a directed cycle draws a private random label, reads
the labels of its two neighbors and chooses one of two colors.
We determine the minimum expected fraction of monochromatic edges
over all common measurable rules. For every cycle of length at
least four it is
\[
 p_*=\frac14-\frac{u_T(1-u_T)^2}{16}=0.2411583850844628\ldots,
\]
where $r$ is the positive root of $r^3+3r=1$ and $u_T$ is
the smallest positive root of $(4-6r^2)u^3-9u^2+6u-1=0$.
An explicit recursive rule attains the bound. To prove optimality,
we allow a payment for an omitted interval of labels. Among
maximizers with the same total length and the same gap between
the two cuts, we choose one with the shortest retained interval.
After reflection and rescaling, the unchanged part of the rule
competes in the same enlarged problem. This comparison recovers
the parameters of the recursion. The proof is written for a human reader, and its numerical
comparisons, some with small margins, can be confirmed in exact
rational arithmetic.
An existing Lean formalization establishes the theorem by a
different argument.
\end{abstract}

\section{Introduction}

We consider a basic symmetry-breaking task in distributed computing. A directed cycle is to be $2$-colored by a randomized algorithm that runs for one round. Every node draws a private random label, learns the labels of its two neighbors, and outputs a color. No one-round algorithm can avoid monochromatic edges altogether, so the question is how few it must leave.

Formally, let $X_0,X_1,X_2,X_3$ be independent random variables, uniform on $[0,1]$. A \emph{one-round algorithm} is a measurable map $f\colon[0,1]^3\to\{0,1\}$. Every node $i$ draws a private label $X_i$ and outputs $f(X_{i-1},X_i,X_{i+1})$. On a cycle of length at least four the expected fraction of monochromatic edges is
\[
 p(f)=\Pp\{f(X_0,X_1,X_2)=f(X_1,X_2,X_3)\},\qquad p_*=\inf_f p(f).
\]
Nodes know the direction of the cycle but have no identifiers and share no randomness, so $p_*$ measures the price of breaking symmetry with a single round of communication.

Flin, Raevskaya, Stimpert, Suomela and Yang~\cite{flin}, motivated by the study of distributed quantum advantage, proved $0.23879\le p_*<0.24118$, improving the earlier bounds $0.2$ and $0.25$. They sandwich $p_*$ between the optimal monochromatic fractions of two families of finite de Bruijn graphs and show that both converge to $p_*$. Their lower bound uses a dual certificate for a semidefinite relaxation on the graph with distinct labels over $10^6$ symbols. Their upper bound comes from an explicit rule whose exact value, $94835/393216$, is recorded in their formalization~\cite{flinlean}, and in searching for it they found it useful to restrict attention to rules that are monotone in each coordinate. Both bounds are machine-checked. Yonezu~\cite{yonezu} later gave an explicit coloring certificate on $497$ symbols with value $14714994317/497^4=0.2411762\ldots$, a slightly smaller upper bound. These bounds left the exact value open.

\begin{theorem}\label{main}
Let $r>0$ satisfy $r^3+3r=1$, and let $u_T$ be the unique root in $(0.2546266,\,0.2546267)$ of
\[
 (4-6r^2)\,u_T^3-9u_T^2+6u_T-1=0 .
\]
Then
\[
 p_*=\frac14-\frac{u_T(1-u_T)^2}{16},
\]
and the infimum is attained by a measurable rule.
\end{theorem}

Numerically
\begin{gather*}
 r=0.32218535462608559\ldots,\qquad u_T=0.25462665056143069\ldots,\\
 p_*=0.24115838508446285476\ldots .
\end{gather*}
The value lies approximately $1.95\times10^{-5}$ below the value $94835/393216$ of the construction of~\cite{flin,flinlean} and $1.79\times10^{-5}$ below that of~\cite{yonezu}, and it closes the gap of width $2.4\times10^{-3}$ between the bounds of~\cite{flin}.

After its first step the optimal rule uses the same procedure
at every depth on rescaled, reflected versions of the original
three labels (Section~\ref{sec:alg}). In the proof of optimality
we allow the two neighbors to play different roles. We prove that
we can take an optimum monotone in each coordinate, with the
direction reversed in the center (Section~\ref{sec:structure}).
Recursion and symmetry of the rule are conclusions about the
construction. We leave uniqueness up to symmetries and changes
on null sets aside.

\paragraph{Related quantities.} Two consecutive outputs have the same marginal law, so the transitions from color $1$ to color $0$ and from $0$ to $1$ are equally likely, each with probability $(1-p(f))/2$. Among one-round rules, the maximum expected density of a directed cut is $(1-p_*)/2$, and that of an ordinary cut is $1-p_*$. Closely related extremal problems are studied by Majer and Novaga~\cite{majer}, for independent sets in de Bruijn graphs, and by Vijendran, Koh and Assad~\cite{vij}, who compare classical local rules on the cycle with the quantum approximate optimization algorithm.

\paragraph{How to read the lower bound.}
The algorithm splits the labels at a single cut. An arbitrary
optimum can present two different cuts, one for each neighbor.
Even knowing the cuts need not determine how it treats low
labels. The difficulty is to prove optimality without assuming
that an optimum has the form of the construction.

Sections~\ref{sec:structure}--\ref{sec:strategy} reduce this
freedom to two monotone curves. The area by which each curve
rises above its initial value measures the cost of imposing
the low decisions. Section~\ref{sec:strips} introduces a larger
optimization problem in which one may discard an interval
of labels and receive a payment that depends on its length
and the gap between the cuts. We compare the two problems in
both directions. The first comparison uses the areas to pay
for changing the rule. In the other direction the part of
the optimizer left after the change supplies a competitor
in the same enlarged problem. The resulting inequality
forces the gaps to vanish and determines the exact value.

The appendices give the technical arguments, including the
inequalities used in both comparisons. The last appendix
identifies the relation to the formal proof~\cite{formal},
which establishes Theorem~\ref{main} independently.

\section{The optimal algorithm}\label{sec:alg}

Write $M(f)$ for the probability of a one and $J(f)$ for
the probability of adjacent ones. The probability of a transition
from one to zero is $M-J$, so
\[
  p(f)=1-2M(f)+2J(f),\qquad S_\tau(f)=\tau M(f)-J(f).
\]
We call $S_\tau$ the \emph{score} at price $\tau$. Our goal is to maximize $S_1$. Another price will appear when we evaluate the
algorithm on a smaller interval.

On any interval $I$ we use unnormalized Lebesgue integrals
\[
 M(f)=\int_{I^3}f,\qquad J(f)=\int_{I^4}f(x,i,y)f(i,y,z).
\]
In particular, transplanting $f$ from the unit interval to one
of length $s$ multiplies $M$ by $s^3$ and $J$ by $s^4$. The new
score at price $\tau$ is $s^4S_{\tau/s}(f)$.
We specify the interval when necessary, as in $S_\tau(f;I)$.

\subsection{One layer of the rule}
With a low label, a node claims color one if at least one of its neighbors
is high. A high label next to a low label takes color zero.
If all three are high, the node reverses the order of the labels,
applies a second rule and complements its answer.
The second rule first removes a layer using a local minimum,
then calls the original procedure with new parameters on
the retained interval (Figure~\ref{fig:layer}).

\begin{figure}[ht]
\centering
\begin{tikzpicture}[x=12cm,y=1cm,font=\small]
\def\cut{.373}\def\cutb{.655}
\fill[blueblack!12] (0,0) rectangle (\cut,.59);
\fill[sea!14] (\cut,0) rectangle (\cutb,.59);
\fill[rust!11] (\cutb,0) rectangle (1,.59);
\draw (0,0) rectangle (1,.59) (\cut,0)--(\cut,.59) (\cutb,0)--(\cutb,.59);
\node at (.186,.295){low};
\node at (.515,.295){retained};
\node at (.827,.295){removed};
\foreach \x/\n in {0/0,\cut/w,\cutb/{w+b},1/1}
 \node[above] at (\x,.59){$\n$};
\node[left] at (-.02,.29){$x$};
\draw[<-,blueblack] (\cut,-.24)--(1,-.24);
\draw[blueblack] (\cutb,-.17)--(\cutb,-.31);
\foreach \x/\n in {\cut/s,\cutb/{s-b},1/0}
 \node[below] at (\x,-.30){$\n$};
\node[left] at (-.02,-.52){$1-x$};
\end{tikzpicture}
\caption{One layer in the original labels. The first test uses the upper scale.
When all three labels are high, use the lower scale. If any
rank is below $s-b$, test for a local minimum. Otherwise recurse.}
\label{fig:layer}
\end{figure}

Let $r$ be as in Theorem~\ref{main} and put
\[
 \tau_T=\frac{2}{2+r-r^2},\qquad W=\frac{1-r^2}{2+r-r^2},\qquad \gamma_T=\frac{2+3r^2}{384}.
\]
Fix a \emph{split point} $w\in(0,1)$ and write $s=1-w$.
Labels below $w$ are low and all others high.
Given a \emph{retained length} $b\in(0,s)$ and an inner rule
$\varphi$, define the rule $R_{w,b}[\varphi]$ as follows.
\begin{enumerate}
\item If all three labels are below $w$, output $0$. If some but not all are below $w$, output $1$ exactly when the center label is below $w$.
\item If all three labels are at least $w$, replace each label $x$ by its rank $x'=1-x\in[0,s]$ and output the complement of the bit computed in step 3.
\item If some rank is below $s-b$, output $1$ exactly when the center rank is strictly smaller than both outer ranks (a local minimum). Otherwise rescale each rank $z\mapsto (z-s+b)/b\in[0,1]$ and output $\varphi$ of the rescaled ranks.
\end{enumerate}
To define $f_T$, use $w=W$ and $b=r$ and recurse in step 3. The new label for $x$ in the retained interval is $T(x)=(W+r-x)/r$. Conditional on reaching that interval the new label is again uniform on $[0,1]$. Thus a triple reaches depth $n$ with probability $r^{3n}$. The finite stopping sets are measurable. Assign zero to triples that never stop. This defines a measurable rule satisfying $f_T=R_{W,r}[f_T]$ almost everywhere. The qualification matters. At $x=(W+r)/(1+r)$ one has $T(x)=x$, so a pointwise identity on $(x,x,x)$ would require a bit to equal its complement.

The optimal algorithm is
\[
 f_*=R_{w_*,\,b_*}[f_T],\qquad w_*=\frac{1-u_T}{2},\qquad b_*=\frac{u_T}{\tau_T}.
\]
Thus the first layer uses the parameters $(w_*,b_*)$, and inside its retained cube $f_T$ takes over with the fixed parameters $(W,r)$. All recursive calls are local computations on the three labels seen by a node, so the rule uses one round. The model allows real labels and imposes no bound on local computation.

\subsection{The score of a split}
\begin{proposition}\label{prop:upper}
$p(f_*)=\tfrac14-u_T(1-u_T)^2/16$. In particular $p_*\le\tfrac14-u_T(1-u_T)^2/16$.
\end{proposition}

\begin{proof}
Fix a price $\tau$, write $s=1-w$ and $k=2s-\tau$, and consider $R_{w,b}[\varphi]$ with inner rule $\varphi$. Denote by $g$ the bit computed in step 3, before complementation. Outside the high cube an output of one requires a low
center and at least one high neighbor, with probability
$w(1-w^2)$. Only two patterns of four labels can give adjacent ones.
\begin{description}[leftmargin=4.8em,style=multiline]
\item[HLLH] Both centers are low. Each needs its other
neighbor to be high. This contributes $w^2s^2$ to $J$.
\item[HHHH] If one window is entirely high, so is the other.
Otherwise the latter has a high center next to a low label
and must give zero. On the high cube complementation replaces
$M(g)$ by $s^3-M(g)$ and $J(g)$ by $s^4-2sM(g)+J(g)$.
\end{description}
Thus the first split gives the identity
\begin{equation}\label{eq:first-split}
 S_\tau(R_{w,b}[\varphi])
  =\tau w(1-w^2)-w^2s^2+s^3(\tau-s)+S_k(g;[0,s]).
\end{equation}
This explains the price $k=2s-\tau$. The same identity holds
if we replace step 3 by \emph{any} measurable rule $g$ on the
reflected cube. The contribution $S_k(g;[0,s])$ will be our
only unknown once the first split has been justified.

On the part of the reflected cube outside the retained cube the minimum rank occurs at the center one third of the time, by symmetry. Adjacent strict local minima are impossible. When only one window lies outside the retained cube, its unshared rank is below $s-b$ and its center cannot be the minimum. Thus, writing $L=S_{k/b}(\varphi)$ for the score of the inner rule at price $k/b$, the mass term uses three independent labels and the adjacent mass uses four. Rescaling therefore gives
\[
  S_k(g;[0,s])=k(s^3-b^3)/3+b^4 L.
\]
Write $N(\tau,w)=\tau w(1-w^2)-w^2s^2+s^3(\tau-s+k/3)$. The full score is $N(\tau,w)+b^4(L-k/(3b))$.

At $\tau=\tau_T$, $w=W$ and $b=r$ one has $k=r\tau_T$ and the identity
\[
 \tau_T/3+8\gamma_T\tau_T^4=N(\tau_T,W)+8\gamma_T(r\tau_T)^4,
\]
which follows from $r^3+3r=1$. Hence the score $L_T$ of $f_T$ satisfies $L_T-\tau_T/3-8\gamma_T\tau_T^4=r^4\bigl(L_T-\tau_T/3-8\gamma_T\tau_T^4\bigr)$, so $L_T=\tau_T/3+8\gamma_T\tau_T^4$, and whenever $b=k/\tau_T$ satisfies $0<b<s$, retaining $f_T$ contributes $8\gamma_T k^4$ beyond the local-minimum value. At price $1$ with $w=w_*$ and $b=b_*$ the reflected price is $k=u_T$, so the rescaled inner price is $k/b_*=\tau_T$, and
\[
 p(f_*)=1-2\bigl[N(1,w_*)+8\gamma_T u_T^4\bigr]=\tfrac14-\tfrac{u_T}{12}+\tfrac{u_T^2}{4}-\tfrac{u_T^3}{4}+\bigl(\tfrac16-16\gamma_T\bigr)u_T^4 .
\]
The derivative of the displayed quartic vanishes exactly when $(8-768\gamma_T)u_T^3-9u_T^2+6u_T-1=0$, and $8-768\gamma_T=4-6r^2$. Writing this quartic as $B_T(u_T)$, the identity $B_T(u_T)-\bigl[\tfrac14-u_T(1-u_T)^2/16\bigr]=u_T B_T'(u_T)/4$ gives the stated value.
\end{proof}

\section{Choosing an optimizer}\label{sec:structure}
Throughout, equivalence and decisions of rules
are understood up to null sets. Either window takes a null set of triples
to a null event on quadruples. Thus we may always start with a Borel
representative. We write $x_+=\max(x,0)$. Finite decimals in inequalities
are rationals.

\begin{lemma}[Sorting the two windows together]\label{lem:selection}
On the unit interval at each price there is an optimizer of least mean among \emph{all}
optimizers, nondecreasing in the two outer labels and nonincreasing
in the center. We call such monotonicity alternating.
\end{lemma}

\begin{proof}
Sort the ones into an upper interval in each first-coordinate fiber,
then a lower interval in each center fiber and finally an upper interval
in each last fiber. Each sort preserves $M$ and preserves monotonicity
already obtained, since nested sets have ordered lengths.

To compare $J$, process the \emph{four} labels of the two windows
from left to right, sorting in both windows wherever the label occurs.
With the other three labels fixed, an end label preserves the product
integral. At a shared label the two sets of ones become opposite
intervals. Their intersection now has the least possible length
$(a+b-1)_+$ for their two lengths $a,b$. This proves the comparison
by Fubini, since each window undergoes the three sorts in the prescribed
order. Sorting just the first coordinate in both windows could increase
$J$.

For compactness take a subsequence stable on all rational triples by
diagonal extraction. A sequence of monotone bits stable on a dense set
can be unstable at only one point, since a stable point between two
others forces stability at one of them. Apply this successively to each
coordinate, keeping the later ones rational. Fubini gives stability
almost everywhere, with alternating pointwise liminf. Both moments
converge by dominated convergence. Thus we can maximize the score
and then minimize the mean.
\end{proof}

\section{What can be changed at an optimum}\label{sec:calculus}
Fix an alternating price-one optimizer of least mean, called
the \emph{selected rule}. For an alternating rule define
\[
 F(x,y)=\int_0^1 f(x,i,y)\dd i,\quad
 U(x)=F(x,1-),\quad V(y)=F(1-,y),\qquad q=U(0+),\quad t=V(0+).
\]
Then $f(x,i,y)=\1[i<F(x,y)]$ off the null graph of $F$, and $F$ is
nondecreasing in both arguments. Thus $q$ is the greatest height
the center can reach with its first neighbor arbitrarily low. The
other neighbor gives $t$. Reversing the outer coordinates exchanges
$t,q$ without changing either moment. We orient the selected rule
so $t\le q$. A bar on a rule denotes this reversal.

Figure~\ref{fig:trace} gives a useful example. When the neighbors
are both high and at least one lies in the removed interval, the
test after reflection and complementation is $i<\max(x,y)$.
In the retained square the same calculation repeats. One may
first stop the recursion at finite depth with the zero rule.
The resulting thresholds give alternating rules by induction,
and the rules stabilize almost everywhere.
\begin{figure}[ht]
\centering
\begin{minipage}[c]{.50\linewidth}
\centering
\begin{tikzpicture}[x=6cm,y=6cm,font=\small]
\def\A{.373}\def\B{.655}
\fill[blueblack!12] (0,0) rectangle (1,1);
\fill[white] (0,0) rectangle (\A,\A);
\fill[sea!13] (\A,\A) rectangle (\B,\B);
\fill[rust!11] (\A,\B) rectangle (1,1);
\fill[rust!11] (\B,\A) rectangle (1,\B);
\draw[blueblack] (0,0) rectangle (1,1) (0,\A)--(1,\A) (\A,0)--(\A,1)
  (\A,\B)--(\B,\B)--(\B,\A);
\draw[rust,thin] (\B,\B)--(1,1);
\foreach \p/\a in {0/0,\A/w,\B/{w+b},1/1}
 \node[below] at (\p,0){$\a$};
\foreach \p/\a in {\A/w,\B/{w+b},1/1}
 \node[left] at (0,\p){$\a$};
\node at (.187,.187){$0$};
\node at (.187,.684){$w$};
\node at (.684,.187){$w$};
\node[sea] at (.514,.514){$F_{\rm in}$};
\node[rust] at (.616,.84){$y$};
\node[rust] at (.84,.616){$x$};
\node[above] at (0,1.01){$y$};
\node[right] at (1.01,0){$x$};
\end{tikzpicture}
\end{minipage}\hfill
\begin{minipage}[c]{.48\linewidth}\small
Take $w=w_*$ and $b=b_*$ from the construction.
For fixed neighbors $x,y$ the diagram shows the cutoff for
the center. In the retained square let
$z_v=(w+b-v)/b$. Reflection and complementation give
\[
 F_{\rm in}=w+b-b F_T(z_x,z_y),
\]
where $F_T$ is the cutoff for $f_T$.
The two outer traces agree,
\[
 U(x)=V(x)=
 \begin{cases}
 w&x<w,\\
 1&x>w .
 \end{cases}
\]
Inside the open square, however, the cutoff is strictly
less than one almost everywhere.
\end{minipage}
\caption{The threshold $F$ of the constructed rule $f_*$. A trace
can be one on a whole interval even when the plateau $\{F=1\}$
has zero area.}
\label{fig:trace}
\end{figure}

\subsection{Single entries, pairs and labels}
Write
\[
 N(x,i)=\int f(z,x,i)\dd z,\qquad Y(i,y)=\int f(i,y,z)\dd z
\]
for the incoming and outgoing degrees. For an unrestricted optimum
at price $\tau$,
\begin{equation}\label{eq:response}
 N(x,i)+Y(i,y)<\tau\ \Longrightarrow\ f(x,i,y)=1\
 \Longrightarrow\ N(x,i)+Y(i,y)\le\tau .
\end{equation}
Indeed, on changing entries with $x<r<i$ alone, consecutive windows
cannot both change. The score increment is exactly the integral of
the change times $\tau-N-Y$. Repeat with $i<r<x$ and take rational
$r$. For the selected rule a one on a tie can be deleted at no
cost, contradicting minimal mean if it occurs with positive measure.
Thus $f=\1[N+Y<\tau]$ almost everywhere for the selected rule.
The weak implications apply also on entries left free when some
bits are prescribed.

\begin{lemma}[Comparison at a pair]\label{lem:pair}
At almost every pair $(x,y)$ an optimum maximizes
\begin{equation}\label{eq:pay}
 \tau(|P|+|R|)-|P||R|
 -\int_P N(z,x)\dd z-\int_R Y(y,z)\dd z
\end{equation}
over measurable incoming and outgoing sections $P,R$. Its actual
payoff $\pay_\tau(x,y)$ uses $P=\{z:f(z,x,y)=1\}$ and
$R=\{z:f(x,y,z)=1\}$. With prescribed ones or zeros the comparison is over sections
respecting those prescriptions.
\end{lemma}
\begin{proof}
Make the proposed changes on a set $C$ of pairs inside a product
of disjoint intervals. No triple can have both adjacent pairs in
$C$. The mass changes add. In a quadruple the two windows can
interact at the shared pair, giving exactly the product term in
\eqref{eq:pay}, or at the two disjoint ends, of measure $|C|^2$.
Thus the integral of the trial advantage over $C$ is at most $|C|^2$.
An advantage bounded away from zero on a set of positive measure
would persist on arbitrarily small such sets, by nonatomicity
and a countable cover off the diagonal. Rational interval unions,
with prescribed entries restored, give the assertion simultaneously
by continuity in measure. One may also use any fixed measurable
family of trials.
\end{proof}

For the third comparison give the labels density $1+\epsilon D$,
where $D$ is bounded, and denote the resulting unnormalized moments
by $M_\epsilon,J_\epsilon$. Put $Z=1+\epsilon\int D$. The normalized
law can be sampled by a quantile map on the original labels. At an
optimum the polynomial
\[
 \tau ZM_\epsilon-J_\epsilon-S_\tau(f) Z^4
\]
is therefore nonpositive for small $\epsilon$ of either sign and
zero at zero. Thus the linear coefficient vanishes. We call this
single-label stationarity. In particular with $D=\1_C$ the score
integrals counting a marked label in each possible position, with
multiplicity, give $|C|(3\tau M-4J)$. In limits involving one or more
fixed ranks we always use simultaneous regular sections, available by
Fubini for the finitely or countably many comparisons involved. Limits
of monotone sections in integrals use bounded convergence. A limiting
section need not be the section at the boundary rank.

\begin{lemma}[When a tied pair must be full]\label{lem:reset}
Consider a comparison of the form \eqref{eq:pay} on incoming
and outgoing domains $I,J$ at price $b$, with charges $r,d$.
Write $E\subset I$ for the omitted incoming labels and
$R\subset J$ for the actual outgoing set. The advantage over
taking all of $I$ and none of $J$ is
\begin{equation}\label{eq:reset}
 \int_E(r-b)+\int_R(|E|-(|I|-b)-d).
\end{equation}
Suppose this is zero on a measurable set of pairs, and the change
to the proposed sections has exactly the integrated score difference,
also under a specified change of label masses. Suppose both rules are
stationary for this change after subtraction of the same benchmark.

Assume $r-b\le-\delta<0$ on $E$. Under the change suppose
$r-b$ is fixed there, $d$ does not decrease on $R$, and the
measure on $R$ is fixed. Let $|I|-b$ increase at unit rate,
with mass added on $E$ at a nonnegative density of integral at
most one. Then $E,R$ are null at almost every such pair.
\end{lemma}
\begin{proof}
Expand the two payoffs to get \eqref{eq:reset}.
If $|E|$ gains mass at rate $\rho$, the derivative is at most
$-\delta\rho-(1-\rho)|R|$. The derivative of the pair weight
multiplies zero. Thus stationarity forces $\rho=|R|=0$
almost everywhere. Now \eqref{eq:reset} forces $|E|=0$.
The assertion also holds with the two domains exchanged.
All applications use bounded densities varying affinely, so
differentiation under the integral is immediate.
\end{proof}

\subsection{The lower corner at price one}
For the selected optimizer put
\[
 j=1-M-2p_*,\quad H=M-2p_*,\quad
 \kappa=j+H=1-4p_* > .035366 .
\]
The strict bound uses Proposition~\ref{prop:upper}.
Selection and complementation give $M\le1/2$, so $j\ge H$.
For any optimizer $v$ give a new label mass $\epsilon$, rescale
the old labels, and on windows containing the new label output one
just when it is central. The new score is
$(1-\epsilon)^3M(v)+\epsilon-(1-\epsilon)^4J(v)-\epsilon^2$.
Its right derivative at zero is nonpositive. Thus
$3M(v)-4J(v)\ge1$. Applied to $1-f$ this gives $H\ge0$.

\begin{lemma}[Bottom balance]\label{lem:low}
Write $L(i)=Y(0+,i)$ and $R(i)=N(i,0+)$. For an alternating optimum with strict response and $j>0$
\[
 L(i)=\1[i<q](1-U(i)),\qquad R(i)=\1[i<t](1-V(i)).
\]
Moreover $F(x,y)>0$ iff $R(x)+L(y)<1$ almost everywhere, and
\begin{equation}\label{eq:j}
 0<j=\int_0^t\int_0^q(1-U(y)-V(x))_+\dd y\dd x\le qtu,
 \qquad u=1-q-t>0 .
\end{equation}
\end{lemma}
\begin{proof}
Off a graph $Y(i,y)>0$ iff $y<U(i)$. For $i<q$ we have $Y(x,i)>0$
for $x>0$, hence $N(x,i)<1$ almost everywhere. Response implies
that $N(i,y)=1$ precisely when $Y(i,y)=0$. By alternation $L(i)$
is the length of these full sections. For $i>q$ it vanishes by
definition of the cut. Reversal gives $R$.

Apply single-label stationarity to $(0,s)$ and divide by $s$.
Let $s\downarrow0$. With $B(x,y)=\1[F(x,y)>0]$, every alternating
optimum $v$ at price one satisfies, using its own traces,
\begin{equation}\label{eq:low-any}
 3M(v)-4J(v)\le\iint [L+R+B(1-L-R)]
   \le1+\iint(L+R-1)_+ ,
\end{equation}
where $L=L(y),R=R(x)$. The first inequality discards end occurrences
of the marked label in adjacent ones. With strict response they vanish in the
limit. A limiting one in the first position gives a full incoming
section at the next pair, precluding a following one. The other end
is symmetric. Also, as the center decreases to zero the incident
sum decreases to $R+L$. A one requires a strict inequality at a
positive center, proving the test for $B$. Therefore both bounds
are equalities. Use $3M-4J=1+j$ and $0<j\le qt(1-q-t)_+$
for the selected rule. Conversely, for a strict optimum with $t,q,u>0$ the integral is positive near zero, so the lemma applies as well.
\end{proof}

Define the two areas $A,B$ and the correction $\pi$ by
\begin{gather*}
 d(y)=U(y)-q\quad(y<q),\qquad b(x)=V(x)-t\quad(x<t),\\
 A=\int d,\qquad B=\int b,\qquad \pi=\iint(d+b-u)_+ .
\end{gather*}
Here and below the rectangle for the last integral is
$(0,t)\times(0,q)$. Then $j=qtu-tA-qB+\pi$.

\begin{lemma}[Clipping]\label{lem:clip}
The two overflows agree. More precisely,
\begin{gather}
 O=\int(d-u)_+=\int(b-u)_+\le|\{d>u\}|\,|\{b>u\}|,\qquad
 O u^2\le(A-O)(B-O), \label{eq:overflow}\\
 u[\pi-(q+t)O]\le(A-O)(B-O),\qquad
 j\le qtu\left(1-\frac{A-O}{qu}\right)
              \left(1-\frac{B-O}{tu}\right). \label{eq:product}
\end{gather}
Moreover $(d-u)_+\le (B-O)/u$ almost everywhere.
\end{lemma}
\begin{proof}
At $(x,y)$ let $y\downarrow0$ first. The incoming set tends to
$(V(x),1)$ for regular $x<t$ by Lemma~\ref{lem:low} and alternation.
The incoming expense tends to $\int_{V(x)}^1 N(z,x)\,dz=0$. With incoming set $P$ fixed, optimizing the outgoing choice contributes
$\int(1-|P|-Y(y,z))_+\dd z$. Thus letting $x\downarrow0$ gives for
the limiting maximum
\[
 1-t+\int(t-L(z))_+\dd z=1-qt+\int(d-u)_+ .
\]
This maximum is independent of the order of limits, since changing
either charge in \eqref{eq:pay} changes every payoff by at most
the $L^1$ distance. Reversal gives equality of the overflows.
Starting with $(t,1),(q,1)$, which give $1-qt$, add the two overflow
sets simultaneously, gaining $2O-|\{d>u\}|\,|\{b>u\}|$. This proves
\eqref{eq:overflow}, since the integrals clipped at $u$ dominate
$u$ times those lengths. Finally $u(d'+b'-u)_+\le d'b'$ for
$d'=\min(d,u)$, $b'=\min(b,u)$. Integrate and use the formula for $j$. For the last assertion start with
the two original sections and add just the $b$ overflow set,
attaining the limiting maximum. No part of the $d$ overflow set
can improve it, so $(d-u)_+\le|\{b>u\}|\le(B-O)/u$.
\end{proof}

\subsection{Removing low labels}
\begin{lemma}[Deleting an interval]\label{lem:delete}
Let $f$ be an alternating optimizer on the unit interval at price
$\tau\le1$. For $0<w<1/2$ let $f'$ be its restriction to $(w,1)$.
Then
\begin{equation}\label{eq:delete}
 S_\tau(f)=S_\tau(f')+w(3\tau M-4J)
 -\int_{(0,w)^2}\pay_\tau .
\end{equation}
\end{lemma}
\begin{proof}
A one at a peak $x,y<i$ in $(x,i,y)$ implies
$N(x,i)\ge1-x$, $Y(i,y)\ge1-y$ by alternation. Thus two labels
below $w$ at distance two in a contributing word force the
intervening label below $w$. Mark the low labels. If $n$ counts
marks and $l$ adjacent pairs of marks, then $n-l$ counts runs.
The only other possibility for two runs is a quadruple
$(x,i,j,y)$ with just its ends low. If both bits are one and
$i\ge j$, then $N(x,i)\ge1-x$ by alternation applied to the
first bit, and $Y(i,j)\ge1-y$ by the second. This contradicts
response at $(x,i,j)$. Reverse for $i<j$.
Thus the indicator of retention is $1-n+l$ on contributing words.
Integrating $n$ gives the term from stationarity. Integrating $l$
gives the pair payoff, since a shared pair counts the product and
each end pair counts one of the two expenses in \eqref{eq:pay}.
\end{proof}

\section{How far can the two traces rise?}\label{sec:strategy}
The rule of Section~\ref{sec:alg} makes the same comparison
with the low interval for both neighbors. An arbitrary alternating
optimum has two cuts $t$ and $q$, and each trace can rise even
before it reaches its cut. The first step is to bound the combined
cost of those rises.

Write $\kappa_T=u_T(1-u_T)^2/4$.
Thus $\kappa\ge\kappa_T$ by Proposition~\ref{prop:upper}.
For reference, $\kappa_T>.035366$ and $8\gamma_T>Q_0=.048154379336$.
These bounds follow by substitution using
$.32218535462608<r<.32218535462609$ and the bracket in
Theorem~\ref{main}. The same substitution checks the endpoint signs
of $12B_T'$ in that theorem. The derivative of the cubic $12B_T'$
is at least $9.75k^2-18k+6>0$ for $0\le k\le.421$.
In particular $B_T$ has its strict minimum there at $u_T$.

\begin{lemma}[Bounds on the two rises]\label{lem:preliminary}
There is an alternating optimum with strict response,
$0<t\le q\le 1/2$ and $u=1-t-q>0$ for which
\[
 \kappa\le u(1-u)^2/4\le1/27 .
\]
In particular $.254<u<.419$ and $p_*\ge13/54$.
Write $\sigma=(A-O)/(qu)$ and $r_1=(B-O)/(tu)$.
One of the following estimates holds.
\begin{enumerate}[label=(\roman*)]
\item\label{it:short}
$\sigma+r_1<.048$, $q-t\le.052t$ and
\[
 \kappa\le qtu[1-.976(\sigma+r_1)] .
\]
\item\label{it:long}
$O=0$, $\sigma<.046$, and there are positive $w,z$ with
$w+z=t+q$ and $z>A/u$ such that
\[
 \kappa\le wzu(1-\sigma)-(z-A/u)B .
\]
\end{enumerate}
\end{lemma}

The two products have the same maximum at fixed $u$.
In the first case the two factors are the low cuts. In the
second, some of the length of the larger one is transferred to
the smaller one. The amount transferred is the length of a
terminal interval where $V=1$.

Here is the idea of the proof in Appendix~\ref{sec:curves}.
At a tie, changing a single entry is free to first order. In fact
one can fill all ties involving a zero degree simultaneously, at
no cost. Reflect the labels and complement. The lower traces of
the new rule are read off from the inverse traces of the old one.
Apply the bottom balance to the two rules together. The gain
from filling ties appears as a subtraction, leaving the integral
of a product of differences of monotone curves. The signs in this
product locate the two lengths that enter the bound. If necessary
we use the new optimum itself to arrange $q\le1/2$.

There is an important reason for keeping the two error terms
in the lemma. Deleting a low interval will cost us a product of
the two areas. The lemma bounds their sum in terms of
\[
 \frac{(1-u)^2}4-\frac{\kappa}{u}.
\]
Thus the cost is quadratic in the shortfall in this bound.
We shall see that the same quantity is, up to scale, a
\emph{derivative}. This lets us pay for the deletion by a change
of length.

\section{Paying for a strip by its length}\label{sec:strips}
We shall maximize a score that allows a part of the interval
to be omitted in exchange for an explicit payment. This lets
us compare rules on cubes of different sizes. The maximum
will turn out to be exactly the score we want.

\subsection{The reflected cube}
Use $u=1-t-q$ as the unit of length, so $N=1/u$, $z=(q-t)/u$
and $T=t/u$. The total length and price are both $N=1+2T+z$.
To see the form of the comparison, suppose for the moment that
the traces stay flat up to the two cuts. As in the algorithm,
prescribe the low decisions. For $x,y,w\in(0,N)$ take
\begin{equation}\label{eq:first-low}
\begin{array}{ll}
 x<T:&\1[y<T+z,\ w>T+z],\\
 w<T:&\1[y<T,\ x>T],\\
 x,w>T,\ y<T:&1 .
\end{array}
\end{equation}
On the high cube require a pair in $(T,T+z)\times(T+z,N)$
to have all incoming and no outgoing labels. This is what
the low trace formula gives when $U=T+z$ below $T+z$.
These prescriptions agree with the first split for $z=0$.

Reflect and complement the rule on the high cube. Initially
this gives a rule $k$ on $(0,1+T+z)$. More generally take
\[
 0\le a\le T,\qquad s=1+a,\quad c=a+z,\quad L=s+z,
 \qquad J=(0,s),\quad X=(s,L).
\]
The two prescribed decisions on the high cube become
\[
 k(X,J,*)=1,\qquad k(*,X,J)=0
\]
with $*=(0,L)$. Set
\[
 \Phi_z(a)=(1+z)L^3/3-za^3/3-za^2/2,
 \qquad Q_\eta(N)=\frac{1-(N-1)^3+3\eta N^4}{24}.
\]
At $a=T$, undo the reflection and complementation and
supply \eqref{eq:first-low}. The score at price $N$,
less $(3+\eta)N^4/8$, is
\[
 S_{1+z}(k)-\Phi_z(T)+\frac{1-(1+z)^4-z^3}{24}
        -Tz^2/4-Q_\eta(N).
\]
This is \eqref{eq:low-count} with $A=0$, by expansion.

\paragraph{One strip.}
Add an initial interval $B=(0,d)$ to the reflected cube,
translating the old labels. With $J,X,L$ now referring to the
enlarged intervals, prescribe as ones meeting $B$ exactly
\[
 (0,L)\times B\times(d,L),\qquad X\times J\times B.
\]
These preserve the two exterior decisions. Only the second rectangle
followed by the first adds adjacent ones. Indeed no one ends in
$X\times J$, and no one starts in $B\times(d,L)$.
The increments of mass and adjacent mass are
$d\,[L(L-d)+zs]$ and $dzs(L-d)$. Thus
\begin{equation}\label{eq:stripS}
 \begin{split}
 \Delta S_{1+z}&=\Phi_z(a)-\Phi_z(a-d)+F(d),\\
 F(d)&=d^2(z/2-d/3)=3dz^2/16-d(d-3z/4)^2/3 .
 \end{split}
\end{equation}
The count holds also for a truncated strip, even if $a-d<0$
and $s-d>0$.

\paragraph{The enlarged problem.}
Allow the missing length $T-a$ the rate $3z^2/16$ in addition
to its increment of $\Phi_z$. There is also a small boundary
correction of order $z^3$ for a short remaining cube. To taper
it to zero take any continuously differentiable nonincreasing
function $\psi$ equal to one up to $.2$ and zero from $.5$ on.
Set
\begin{equation}\label{eq:relax}
 W_\eta=S_{1+z}(k)-\Phi_z(a)+\frac{1-(1+z)^4-z^3}{24}
        -\frac{(T+3a)z^2}{16}-Q_\eta(N)+\frac{z^3}{40}\psi(a).
\end{equation}
When $z=0$, this reduces to $S_1(k)-s^3/3-Q_\eta(N)$.
In this case the payment is attained by filling the omitted
length with local minima, exactly as in Section~\ref{sec:alg}.

For each choice of parameters
\[
 2.38\le N\le3.94,\qquad 0\le z\le.185,\qquad 0\le a\le T
\]
and each measurable rule subject to the two decisions, solve
$W_\eta=0$ for $\eta$. The solution is unique since the slope
is $-N^4/8$.
Let $\widehat\kappa$ be the greatest such $\eta$. We maximize first over
all parameters and rules. For any maximizing pair $(N,z)$, take the least $a$
at this pair.
We may take $k$ alternating. Indeed each sort in
Lemma~\ref{lem:selection} respects both prescriptions, since
the forced ones are final in the outer labels and initial in
the center, and conversely for zeros. After rescaling to a
unit interval take convergent subsequences of the parameters
as well. The prescriptions pass to the limit off the planes
at their limiting boundaries, and all integrals converge.

Since $T>.5$, at $a=T$ the correction vanishes and the score is realized by an actual rule, so
$W_\kappa\le0$ there, also for $N$ slightly outside the indicated range.
We always have $W_{\widehat\kappa}\le0$ on the stated domain.
We do not assume that the enlarged maximum can be realized by
an ordinary rule.

\begin{proposition}[A trial from an unrestricted rule]\label{prop:entry}
We have $\widehat\kappa\ge\kappa$.
\end{proposition}
\begin{proof}
Here is the argument, with the estimates given in
Appendices~\ref{sec:faces}--\ref{sec:wide}. Return to the optimum
from Lemma~\ref{lem:preliminary}. Work in units of $u$.
Delete the low interval of length $T$ and use the complement
on the remaining cube. Lemma~\ref{lem:delete} and a trial at each
low pair give a lower bound for its score. A rise of a trace
in the gap actually \emph{increases} the required score.
The one loss is bounded by a multiple of the product of the
areas of rise.

To see whether the remaining cube can supply this score,
let its upper endpoint move, before reflection. Start when its
length equals its price $1+z$, and increase the length to
$1+z+T$. The score at the start is at most
$(3+\kappa)(1+z)^4/8$ by rescaling. Write $h$ for the length
added so far and $A_X$ for the area of rise of $U$ on
$(T,T+z)$, clipped at height one above its starting value.
The derivative of the score is
\[
 \Phi_z'(h)+hA_X+\Delta(h).
\]
To bound $\Delta$ we need only the three faces obtained by
fixing the current largest label in one of the three positions.
The central face controls both outer ones by alternation.
Moreover, a contribution at a given height constrains the earlier
faces. Comparing the same pair on the two faces gives the integral
bound, for $z<.17$ and $.185\le a\le T$,
\[
 \int_a^T\Delta\le (T-a)3z^2/16+3z^3/128 .
\]
The rate is just the best rate for a single strip. The cubic
term pays for the starting boundary where earlier faces may be
unavailable.

The comparison from the start first gives $z<.17$ and
$T>1.165$. We may therefore stop at $a=.185$.
We need the prescribed pair decisions there. To impose them
we change the rule at pairs in two stages. First, before
the moving comparison, impose the decisions above the height
used for clipping. Then, on the smaller cube, impose the
remaining ones. At a defective pair the cost of the change
is bounded by comparing its two sections with full incoming
and empty outgoing sections. The two costs together are covered
by the credit for the rise in the gap.

After reflection the resulting rule is admissible for
\eqref{eq:relax}. Put
\[
 D=(N-1)^2/4-\kappa N^3\ge0 .
\]
This is $N^3$ times the shortfall in the cubic bound of
Lemma~\ref{lem:preliminary}. By that lemma and the estimates
of Appendix~\ref{sec:first}, which apply once $z<.17$ and
$T>1.165$ are known, the product loss is at most $D^2$, with a
stronger bound $2D^2/3$ when $z\ge.077$. Thus
\[
 W_\kappa\ge-\text{product loss}+z^3/640 ,
\]
where $1/640=1/40-3/128$. But $Q_\kappa'(N)=-D/2$.
Increasing $N$ by $4D$, keeping the small cube fixed, now gives
$W_\kappa\ge0$. This last change is why we allowed the total
length and the length of the cube to vary separately.
\end{proof}

\subsection{The cost of improving on the algorithm}
Put $Q=Q_{\widehat\kappa}(N)$. We will use the identity
\begin{equation}\label{eq:three}
 Q-8\gamma_T=
 \frac{N^4}{8}(\widehat\kappa-\kappa_T)
 +\frac{N^4}{2}[B_T(1/N)-B_T(u_T)] .
\end{equation}
It follows by expanding the quartic in Section~\ref{sec:alg}.
By Proposition~\ref{prop:entry} we have $\widehat\kappa\ge\kappa\ge\kappa_T$.
Since $1/N<.421$, both terms are nonnegative.
In particular $Q\ge8\gamma_T>Q_0$.

\begin{proposition}[The enlarged maximum]\label{prop:relax}
At a maximizing pair $(N,z)$ one has $z=0$ and $Q=8\gamma_T$.
\end{proposition}

\begin{proof}[Proof of Theorem~\ref{main} from Proposition~\ref{prop:relax}]
Equation~\eqref{eq:three} gives $\widehat\kappa=\kappa=\kappa_T$
and $N=1/u_T$. Thus $p_*=(1-\kappa_T)/4$, and
Proposition~\ref{prop:upper} gives attainment.
\end{proof}

Why should the payment be exact? Consider the simplest case
$z=0$ and $a<T$. Since the chosen cube already earns
$s^3/3+Q$, adding local minima outside a smaller cube lets us
compare the two at price one after subtracting their respective
values of $s^3/3$. Decreasing $a$ means removing the lowest
labels. Thus we can stop at the \emph{smallest} cube earning the
required excess. At this cube the outer sections of the rule
persist on a whole initial interval. Even when $z>0$, subtracting
the payment makes the same test available. The final step will turn
the cube above the new cuts into a competitor in the very same
maximization.

\subsection{How to recognize an initial interval}
\begin{proof}[Proof of Proposition~\ref{prop:relax}]
Fix any maximizing pair and choose $a,k$ as above. Write $J=(0,s)$
as before. By testing $a=0$ against the score bound at equal price
and length we first obtain $a>0$. Consider removing an initial
interval of length $\epsilon$ from $J$. Then
\[
 S_{1+z}(k)-S_{1+z}(k;(\epsilon,L))\ge
 \epsilon[\Phi_z'(a)+3z^2/16]+o(\epsilon).
\]
Three tables occur in the derivative, according to which position
contains a rank just above zero. Alternation bounds both outer
tables in terms of the middle one. The derivative bound, together
with minimality of $a$ when $z=0$, forces a positive
area of zeros in that middle table.
Denote by $\alpha,\beta$ the lengths of its sets of nonempty
rows and columns of zeros.

There is one special case. If the zeros form a rectangle across
all rows in $J$, the pair comparison forces exactly the strip decisions
of \eqref{eq:stripS}. Its removal would pay at least as well,
contrary to the choice of $a$. If the strip extends past $a$,
we use the bound for $a=0$ again.

In all other cases $\alpha>a$, $\beta>c$. We first determine
every decision involving the band $X$. The key is to rule out
a one with first rank below $c$ and center above $\beta$.
Compare this pair with its limit at zero. We either obtain
a tie or force the same behavior on a set of higher centers
of uniformly positive length. The tie would break to first
order on adding mass near zero. The second case cannot persist
on a bounded interval.

For the restriction to $J^3$ the price is now $1-z$.
When the band is present we shrink it while expanding the
cube so that the ratio of price to side stays fixed on this restriction.
The resulting derivative forces $z<.072$ and gives a lower
bound on the height $H=a+z/2$. When the band is empty,
deletion of $(0,a)$ gives the required height bound directly.
In both cases $3.90<N<3.94$, and \emph{each rank in $(0,c)$
has the limiting decisions at zero in both outer positions}
on the restricted cube. Appendices~\ref{sec:initial-face}
and~\ref{sec:stop} give the argument.

\paragraph{The price of the next split.}
Call the restriction the child rule. When $z>0$, we use its
optimality only for changes that preserve the ones required
by the fixed exterior, as specified in Appendix~\ref{sec:parent}.
Its two cuts are $\alpha,\beta$.
Put $D=\beta-\alpha$ and $K=1+2H-\alpha-\beta$. We have
$2H<K<1$. After reversing the child if necessary, write the
two cuts in increasing order as $t',q'$. Give every label below
$t'$ the behavior of one in $(0,c)$, by compressing that interval
of labels linearly. Write $\ell$ for the loss in $W_{\widehat\kappa}$,
and $S'$ for the child score of this new rule after deleting $(0,c)$.
Here the score includes no contribution from the band, and the price
stays $1-z$.

The reason for making this change is visible already at $z=0$.
Put $p=(1-K)/2$, $A_X=\int_{t'}^{q'}(U-q')$ using the first
trace in the new order. By counting marked labels as in
Lemma~\ref{lem:delete}, see \eqref{eq:retained}, we get
\[
 S'+\ell=1/3+Q+H^3/3-H(K-H)(p^2-D^2/4)+H(t'-H)A_X .
\]
Compare with the split at $p$ on the unit interval, using a gain
$QK^4$ over local minima on its high cube. Call this reference
score $S_{\rm ref}$. Thus by \eqref{eq:first-split},
$S_{\rm ref}=(1-B_T(K))/2+K^4(Q-8\gamma_T)$.
Subtraction gives
\begin{align}
 S'+\ell-S_{\rm ref}={}&(1-K^4)(Q-8\gamma_T)
   +\frac{(1-K^2)(K-r)^2(3-2rK-K^2)}{48} \notag\\
   &+(H-pK)^2\left(p^2+\frac{H+2pK}3\right)
     +\frac{H(K-H)}4 D^2+H(t'-H)A_X .\label{eq:split-squares}
\end{align}
One can find this factorization by differentiating
$H^3/3-H(K-H)p^2$ in $H$ at fixed $p$. Its derivative is
$(H-pK)(H+p)$. At $H=pK$ use $r^3=1-3r$.

Thus every deviation from the parameters of the algorithm increases
the score required of the smaller cube, up to the loss $\ell$.
When the band is present the square in $D$ becomes a square
in $D-z$, with the sign determined by the order \emph{before}
reversal. There is also a positive multiple of $z^2$.
Appendix~\ref{sec:parent} proves this identity and bounds $\ell$
by a multiple of the product of the two areas of rise.

\paragraph{Returning to the maximization.}
As in Proposition~\ref{prop:entry}, the question is how much score
a moving face can supply. On $(t',s)^3$ we have kept the rule
unchanged. Thus the original response inequalities remain available
there, and we can count the rest of the new score exactly.
In units of $K$, write
\[
 P=1/K,\qquad d=|D|/K,\qquad \delta=z/K .
\]
The ordinary comparison between the integral and the required
score first excludes the alternative \eqref{eq:wide} of
Lemma~\ref{lem:scalar}. This leaves $2.4\le P<3.45$ and $d<.185$.
If the first trace rises at all below $q'$, use the interval
of partners in Figure~\ref{fig:triangle}. A zero in the shaded region contributes to the moving face
and saves a charge in the pair comparison.
If too few partners are available to obtain the derivative bound
directly, fill the missing bits in the new rule. Their gain
cannot exceed the cost of the substitution. Appendices~\ref{sec:residual}
and~\ref{sec:checks} show that in either case the integral
falls short.

\clearpage
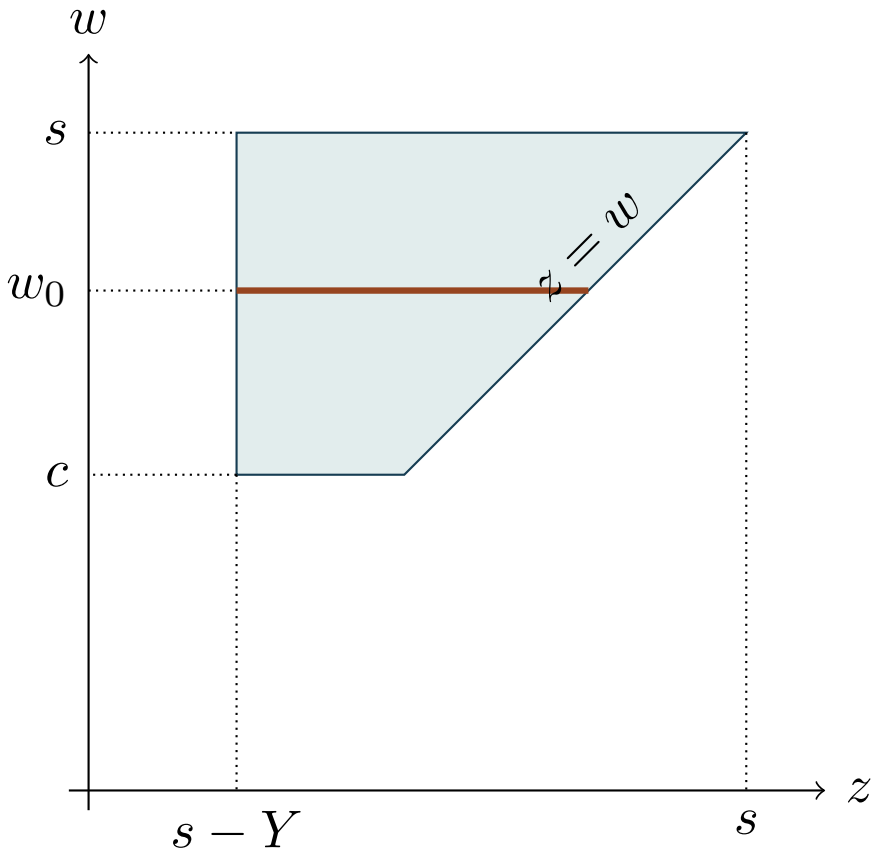
\begin{figure}[ht]
\centering
\begin{minipage}[c]{.39\linewidth}
\centering
\begin{tikzpicture}[x=4.35cm,y=4.35cm,font=\small]
\draw[->] (-.03,0)--(1.12,0) node[right]{$z$};
\draw[->] (0,-.03)--(0,1.12) node[above]{$w$};
\fill[sea!13] (.225,.48)--(.48,.48)--(1,1)--(.225,1)--cycle;
\draw[blueblack] (.225,.48)--(.48,.48)--(1,1)--(.225,1)--cycle;
\draw[densely dotted] (.225,.48)--(.225,0) (.225,.48)--(0,.48)
 (0,1)--(.225,1) (1,1)--(1,0) (0,.76)--(.225,.76);
\draw[very thick,rust] (.225,.76)--(.76,.76);
\node[left] at (0,.48) {$c$};
\node[left] at (0,.76) {$w_0$};
\node[left] at (0,1) {$s$};
\node[below] at (.225,0) {$s-Y$};
\node[below] at (1,0) {$s$};
\node[rotate=45,above] at (.795,.792) {$z=w$};
\end{tikzpicture}
\end{minipage}\hfill
\begin{minipage}[c]{.57\linewidth}\small
Fix a pair $(x,y)$ with outgoing length $Y$.
Each one at $(y,z,w)$ in the shaded region contributes
to the outgoing expense
\[
  \int_{s-Y}^s\!\!\int_0^s f(y,z,w)\dd w\dd z
\]
in \eqref{eq:pay}. Each zero there contributes to the
outer section of the complement at height $w$.
The horizontal segment is the part seen by a single face.
For $Y\ge s-c$ the area is
\[
 (s-c)Y-\tfrac12(s-c)^2 .
\]
For smaller $Y$ the same expression is a lower bound.
\end{minipage}
\caption{How a pair constrains a moving face. Here $s$ is the
total length and $c$ the starting height. Here $s-c$ is the total height through which the face moves.}
\label{fig:triangle}
\end{figure}

It follows that the first trace is flat, so $\ell=A_X=0$.
This has a second consequence. Reflecting and complementing
the unchanged cube gives exactly the two prescribed decisions
for a trial in \eqref{eq:relax} with gap $d$ and the same $N$.
The omitted length is now $l=(N-P+\delta)/2$. The new $a$ exceeds
$.5$, so the boundary correction vanishes. The total
allowance above the reference score, now
$\mathcal B_0(1-z,K)+QK^4$ as in Appendix~\ref{sec:parent},
is in the new units
\[
 l(d^2/4-3d^2/16)=ld^2/16.
\]
By the last comparison in Appendix~\ref{sec:residual} the
terms measuring the error in $K$ and the gaps alone exceed
this allowance unless $d=z=0$. There is then no allowance,
so $Q=8\gamma_T$ by \eqref{eq:split-squares}. In fact we
also obtain $K=r$ and $H=pK$, precisely the height at which
the recursion starts on the reflected cube.
\end{proof}

\paragraph{Provenance and acknowledgments.}
Paris Moschovakos initiated and directed the project and decided
what to release. As recorded with the formal proof~\cite{formal},
GPT-6.3 Astra found the value and wrote the original mathematical
argument and Lean development. Claude Fable 5.2 reviewed that
argument, rebuilt and replayed the original formal proof and checked
the correspondence of the statement with the problem. The new
mathematical arguments, text, programs and internal checks in this
revision were produced using GPT-6.3 Astra. These later checks used
multiple sessions of the same model. Sessions of Claude Opus 5.5
then refereed four points of the new argument: the comparison of the
full and restricted cubes, the two changes of rule and the last
scalar comparison. They reported no error, and the clarifications
they asked for were added with Claude Fable 5.2. No mathematician
outside the project has reviewed the proof. The formal proof certifies
the theorem by its own route. We thank the authors of~\cite{flin}
for the problem and its formal definitions and the developers of
Lean and Mathlib.

\clearpage
\appendix
\section{The upper end of a price-one rule}\label{sec:curves}
We prove Lemma~\ref{lem:preliminary} by comparing two curves.
The first records how far the rule can reach when one
neighbor is high. Its inverse counts the zero sections available
if we change the rule on ties.

\subsection{Comparing a rule with its complement}
Use the selected rule and the notation of Section~\ref{sec:calculus}.
Put $L_0(i)=F(0+,i)$. Then $N(x,i)=1$ precisely when $x<L_0(i)$,
up to the graph, and $L_0(i)\le q$. Set
\[
 X(i)=|\{U\le i\}|,\quad X'(i)=|\{V\le1-i\}|,\qquad
 a(i)=1-U(i),\quad a'(i)=1-V(1-i).
\]
The primes denote reflection and exchange of outer labels, not
differentiation. The choice of values at jumps of monotone traces
does not affect the integrals.
Enlarge $f$ to $f^+$ by setting it to one whenever $N(x,i)=0$ or $Y(i,y)=0$.
This preserves alternation. By strict response each change has original
incident degrees $(0,1)$ or $(1,0)$. On $Y(i,y)=0$ one has
$N(i,y)=|\{x:N(x,i)<1\}|=1-L_0(i)>0$.
Thus adjacent changes have measure zero, since their shared pair would
have both degrees zero. Indeed, a full original section already gives a
one almost everywhere. The linear increment is zero, so $f^+$ is optimal.
Changes of type $(1,0)$ are exactly the triples with $Y(x,i)=Y(i,y)=0$. Indeed, a full incoming degree forces zero outgoing degree by strict response,
and conversely the first zero forces the old value zero, so the second
forces $N(x,i)=1$. Reversing for the other type yields
\[
 \Delta=M(f^+)-M=\int(Xa+X'a').
\]

For regular $y>q$ choose a regular $0<i<q$ with $U(i)<y$.
Then $Y(i,y)=0$ and $N(i,y)=1$ by the low trace formula, so
$f(x,i,y)=1$ for almost every $x$.
Weak response for $f^+$ at these ones gives $N(x,i)\le U(y)$, since
$f^+(i,y,z)=1$ for $z>U(y)$. But $N(x,i)\ge1-V(x)$ for regular $x<t$,
by the reversed full-section formula $Y(z,x)=1$ for $z>V(x)$.
Taking $x\downarrow0$ and using monotonicity gives $U(y)\ge1-t$
for every $y>q$, and likewise $V(y)\ge1-q$ for $y>t$.

Now $j=\int XX'$ by writing $(1-U(y)-V(x))_+$ as a length and
using the exterior inequalities. The integrand vanishes outside
$J=(q,1-t)$ up to endpoints. Consider the alternating optimum
$\bar h(x,i,y)=1-f^+(1-x,1-i,1-y)$. Its two low weights are at most
$X(1-x)$ and $X'(y)$ since $f^+\ge f$ and
$N(x,1-)=1-X(x)$, $Y(1-,y)=1-X'(1-y)$.
By selection $M\le M(\bar h)=1-M-\Delta$. The bound \eqref{eq:low-any}
applied to $\bar h$ yields
\[
 H+\Delta\le j,\qquad H+\Delta
 \le\int(X(1-x)+X'(y)-1)_+\,dx\,dy=\int aa'.
\]
For the last equality the positive part is the length of the intersection
of $\{i:U(i)\le1-x\}$ and $\{i:V(1-i)\le1-y\}$.
Consequently
\[
 \kappa=j+H\le \int P,\qquad P=(X-a')(X'-a).
\]

Put $S=qtu$, $d=a(1-t)$, $e=a'(q)$ and
\[
 D=d/t,\quad r=(B-O)/(tu),\quad \sigma=(A-O)/(qu),\quad
 z=r+\sigma .
\]
On $J$ we have $X,a'\le q$, $X',a\le t$, $a\ge d$, $a'\ge e$.
Thus $\Delta\ge Dj$ and $\kappa\le(2-D)j$. By Fubini
$\int_J X=qu(1-\sigma)$ and $\int_J X'=tu(1-r)$.
Lemma~\ref{lem:clip} gives
\[
 j\le S(1-\sigma)(1-r),\qquad O\le qt\sigma r .
\]
Write $R_f=\int_{1-t}^1P$ and $R_{\bar f}=\int_0^q P$,
and put $\eta(i)=|\{x<q:U(x)>i\}|$. On the right interval
$X(i)\ge q-\eta(i)$ and $\int_{1-t}^1\eta=O$.

\subsection{The sign alternatives}
Define
\[
 P_0=|\{U<1\}|,\quad P_1=|\{V<1\}|,\qquad
 \alpha=1-P_0,\quad\beta=1-P_1 .
\]
These are upper-trace cuts and terminal widths.
For almost all $x,y$ strict response as $i\uparrow1$ gives
\[
 X(x)+X'(1-y)>1\ \Longrightarrow\ F(x,y)=1\
 \Longrightarrow\ X(x)+X'(1-y)\ge1 .
\]
For the first implication the limiting incident sum is below one and
its terms increase with $i$. For the second, take the limit on ones.
Since $X(1-)=P_0$ and $X'(0+)=P_1$, a positive plateau requires
$P_0+P_1\ge1$, and a null plateau requires $P_0+P_1\le1$.
If $P_0+P_1\le1$, then $aa'=0$ almost everywhere, so $H=\Delta=0$.
As $X(i)>0$ for every $i>q$, the integral of $Xa$ forces $P_0\le q$.
Similarly $P_1\le t$, excluding equality $P_0+P_1=1$.

For a null plateau the all-incoming trial at $(i,y)$ gives
\[
 1-\int N(z,i)\,dz\le
 N(i,y)+\int(1-Y(y,z))\,dz .
\]
The right side bounds the actual payoff by dropping the nonpositive
interaction and incoming expense. As $i\uparrow1$, $N(i,y)\to0$ for
almost all $y$ by nullity, and $\int N(z,i)\,dz\to\int U$.
Taking $y\uparrow1$ then gives $\int V\le\int U$ and reversal gives
equality. Since $P_0\le q,P_1\le t$, we obtain
$A-B=q(1-q)-t(1-t)=u(q-t)$.

Suppose now that the plateau is positive, so $P_0+P_1>1$ and
$a(c)+a'(c)>0$ for all $0<c<1$.
We need the projection bound $U(x)\ge P_0$ for $x>\min(q,\beta)$.
Otherwise choose regular $y$ in $(U(x),P_0)$.
Then $X(y)\ge x$ and $U(y)<1$.
For regular $i>U(y)$ the zero outgoing section gives $N(y,i)=1-L_0(y)$
as above. Taking $i\uparrow1$ yields $X(y)=L_0(y)\le q$.
Also $X(y)\le\beta$, since a strict reverse inequality would give
$F(y,z)=1$ for almost every $z$ sufficiently close to one by the
limiting incident test. This contradicts $U(y)<1$.
The reflected projection bound follows as well.

For $c\in[q,1-t]$ consider the expression
$P-XX'+Xa(c)+X'a'(c)$ on $J$.
To the left of $c$ it is at most $t a'(c)$, since the term
$X(a(c)-a)$ is nonpositive and
$aa'+X'(a'(c)-a')\le ta'(c)$.
To the right it is at most $q a(c)$ by reflection.
Integration, using $\kappa\le\int P$, gives
\begin{equation}\label{eq:curve-split}
 H+q(c-q-u\sigma)a(c)+t(1-t-c-ur)a'(c)\le R_f+R_{\bar f}.
\end{equation}
On the right interval $i>1-t$, $P=0$ for $i>P_0$,
while for $i<P_0$ the reflected projection gives $a'(i)\le\beta$.
Thus if $\alpha\ge t$ or $\beta\le q$ we have $R_f\le dO$
using $X(i)\ge q-\eta(i)$.
Similarly $\beta\ge q$ or $\alpha\le t$ gives $R_{\bar f}\le eO$.

Both bounds cannot hold. Indeed $C_0=(1-\sigma)(1-r)$ satisfies
\[
 C_0\ge\frac{\kappa}{2S}\ge\frac{2\kappa}{u(1-u)^2}>
 \frac1{(1+\sqrt u)^2},
\]
since $u(1-\sqrt u)^2\le1/16<2\kappa$. Thus by Cauchy--Schwarz,
$\sigma r\le(1-\sqrt{C_0})^2<u C_0$. Equivalently
$(1-u)\sigma r<u(1-z)$, so $z<1$.
Take $c=q+u\sigma+ut(1-z)/(q+t)$ so both coefficients in \eqref{eq:curve-split}
equal $S(1-z)/(q+t)$. Then $d\le a(c)$ and $e\le a'(c)$
would force $S(1-z)\le(q+t)O$, whereas
$(q+t)O\le(1-u)qt\sigma r<S(1-z)$.
Consequently either $\alpha>t,\ \beta<q$ (forward)
or $\alpha<t,\ \beta>q$ (reversed). At $t=q$ one may exchange the
outer labels and take the reversed case.

\subsection{One cap for both orders}
For a positive plateau, exchange the two outer labels if necessary
so that $\alpha>t$ and $\beta<q$. For the moment $q-t$ may have
either sign. The right integral $R_f$ vanishes. On the left,
$P=0$ below $\beta$. If $U\ge1-t$ almost everywhere on $(\beta,q)$ then
there $P=a'(a-X')\le e(t-X')_+$, giving
$R_{\bar f}\le eO$ since $\int_0^q(t-X')_+\le O$.
This was just ruled out. Hence there is a
regular $y_*\in(\beta,q)$ with $U(y_*)<1-t$.
In particular $F=0$ on $(0,\delta_0)\times(0,y_*)$ for some
$0<\delta_0<t$, by the low sign and $V(0+)=t$.

Use $N_+$ for the incoming degree of $f^+$. For $x<t$ and $i<\delta_0$ we have $N(x,i)>0$ since $x<V(i)$.
Thus $Y(x,i)<1$ by strict response. A missing outgoing one and
$Y(i,z)\le1-y_*$ give $N(x,i)\ge y_*$. Letting $i\downarrow0$
gives $V(x)\le1-y_*<1-\beta$.
For regular $k\in(V(x),1-\beta)$ we have $f(k,x,i)=1$ for almost every
$i$ by the bottom identity. Also $N_+(k,x)\ge1-V(k)$ since
$N(w,k)=0$ above $V(k)$ and the enlargement fills zero degrees.
Weak response for $f^+$ gives $Y(x,i)\le V(k)<1$ almost everywhere.
If $V(x)>1-q$, the low sign gives $F(x,z)>0$ for almost every $z$,
so $Y(x,i)\to1$ as $i\downarrow0$, a contradiction.
Hence $V\le1-q$ below $t$, and common overflow gives $O=0$
and $U\le1-t$ below $q$.

Put $z=q-\beta$ and $w=t+\beta$ for this paragraph,
and put $A_1=\int_\beta^q(U-q)\ge zu\sigma$ by monotonicity.
The cap gives $X'(i)\ge t$ below $q$. Thus
$R_{\bar f}\le e(zu-A_1)$. Applying \eqref{eq:curve-split}
at $c=q+u\sigma$, and increasing $e$ to $a'(c)\le\beta$
in this upper bound, gives
\begin{equation}\label{eq:joint-tail}
 0\le H\le a'(c)[zu-A_1-tu(1-r-\sigma)],\qquad 0<e\le a'(c)\le\beta .
\end{equation}
The bracket is nonnegative. Replace $a'(c)$ by $\beta$ and add
$j\le qtu(1-\sigma)(1-r)$ to obtain
\begin{equation}\label{eq:jointproduct}
 \kappa\le wzu(1-\sigma)+(q\sigma-z)tur .
\end{equation}
In fact $t/q>.16$ since $\kappa\le2qtu$ gives
$8(t/q)/(1+t/q)^2\ge27\kappa>.954$.
If $q\sigma\ge z$, use $r<1-\sigma$ to get
\[
 \kappa\le u(1-\sigma)(\beta z+qt\sigma)
 \le qu(q+t)/4\le 1/[27(1+t/q)]<.03536 .
\]
This proves
\begin{equation}\label{eq:first-cap}
 A/u=q\sigma<z,\quad
 \kappa\le wzu(1-\sigma)\le u(1-u)^2/4,\quad \sigma<.046 .
\end{equation}
For a null plateau $\kappa=j\le qtu$ gives the same cubic
bound. Thus in every case $.254<u<.419$ by the cubic bound.

\subsection{One budget for all cut gaps}
Restore $t\le q$, and consider a null plateau or the signs
$\alpha<t,\ \beta>q$. At equal cuts choose this latter order
if the plateau is positive. Write
\[
 T=B-O,\quad C=u-T/t,\quad \delta=q-t,\quad
 W_0=A-O-\delta C,\quad \zeta=r+\sigma .
\]
Then $\zeta<1$ by the Cauchy--Schwarz estimate above, which
also applies in the null case. Thus $C>0$.
In the positive case we have $0<\alpha<t$ and $O=0$.
Exchange the roles in \eqref{eq:joint-tail}, increasing the multiplier
to $\alpha$ and using $\int_\alpha^t(V-t)\ge(t-\alpha)ur$, to get
\[
 0\le H\le \alpha(W_0-\alpha C),\qquad W_0\ge\alpha C .
\]
In the null case $H=0$ and $W_0=T+\delta T/t\ge0$.
With $l=\alpha$ or $0$ respectively we obtain
\[
 0\le H\le l(W_0-lC)\le ul(q\zeta-\delta-l)
 \le (uq/t)l(t\zeta-l)\le S\zeta^2/4 .
\]
Indeed $\delta+l\le q$ and $\delta l(t-l)\ge0$.
Hence
\[
 .954<\kappa/S\le (1-\zeta/2)^2+\zeta^2/4=1-\zeta+\zeta^2/2,
\]
giving $\zeta<.048$. Since $W_0\ge0$, we have
$\delta/t\le\sigma/(1-\zeta)<.052$. Thus $q<.383$ by
$1-u<.746$. This gives
$\kappa\le S(1-.976\zeta)$ as claimed in
case~\ref{it:short} of Lemma~\ref{lem:preliminary}.

\subsection{Choosing the smaller upper cut}
We are left with $t<q$, $\alpha>t$ and $\beta<q$.
If $q\le1/2$, \eqref{eq:first-cap} and \eqref{eq:jointproduct}
already give case~\ref{it:long}. Suppose $q>1/2$.
Put $p=P_0-q$. The cap and projection give
$0\le zp\le A<.046qu$. Since $wzu\ge\kappa$,
each factor is in $(.254,.419)$. By $t/q>.16$,
$q/z<.746/(.254\cdot1.16)<2.54$ and $2t>.275(1-u)$.
Thus $p<.117u$ and
\[
 \alpha-\beta=2t+u-p-w>.275+.608u-.419>0 .
\]

Every tie of the selected rule has a zero degree. Indeed change
the tied zeros to ones with the first two labels in two disjoint
rational intervals. No consecutive windows change, so the new rule
is also optimal. Under density $1+\epsilon(2v-1)$ each incident
degree of length $l$ has derivative $l(1-l)$ since its section
is a terminal interval. Subtract the stationarity identities.
The original gain on a tie was zero, so the integral of
$N(1-N)+Y(1-Y)=2NY$ over these ties vanishes.
A countable cover proves the assertion.

Hence $h(x,i,y)=1-f^+(1-y,1-i,1-x)$ is a strict optimum.
Indeed at any remaining zero of $f^+$ the incident sum was
strictly above one and can only increase. Also
$F^+(x,y)=\max\{F(x,y),X'(1-x),X(y)\}$ by construction.
The two bottom traces of $F$ are dominated by the added terms,
by Lemma~\ref{lem:low}. Consequently
\[
 U_h(y)=1-X(1-y),\qquad V_h(y)=1-X'(y),
 \qquad(t_h,q_h,\alpha_h,\beta_h)=(\beta,\alpha,q,t).
\]
Thus $0<t_h<q_h\le1-q$, $z_h=u-p$, $u_h=z+p$.

We check the estimates needed to use $h$. First observe that
\[
 A_h=\int_0^{P_0}(U-P_0)_+\le A+p\alpha
 <.094u < (z+p)(u-p)=u_h z_h .
\]
The identity follows by integrating $P_0-X$ from $P_0$ to one.
 The bottom balance,
clipping and exterior bounds apply by strict response. In the
derivation of $\kappa\le\int P$, only the separate inequality
$H+\Delta\le j$ needed minimum mean. Thus \eqref{eq:curve-split}
holds for $h$. Its projection bounds follow directly from
$X\le q$ below $1-t$ and $X'\le t$ above $\beta$.
To start the cap argument take the earlier witness
$y_*>\beta$, $U(y_*)<1-t$. For a regular
$t<x<1-U(y_*)\le\alpha$ we have $U_h(x)\le1-y_*<1-\beta$.
From this witness through \eqref{eq:jointproduct} the proof uses
only those bounds and optimality. Thus $O_h=0$ and the product
estimate holds. Thus \eqref{eq:jointproduct} gives case~\ref{it:long} for $h$,
with $\sigma_h<.046$ as in \eqref{eq:first-cap}. This proves
Lemma~\ref{lem:preliminary}.

\section{A pair and a moving face}\label{sec:faces}
We isolate the calculation used twice in the proof. In both
applications a rule has a band between two cuts and we ask whether
the first trace can rise there. The upper end of the band is $q$.
Use units in which the distance from $q$ to the start of the final
length $T$ is one.

\subsection{Data for the comparison}
Write $k$ for the rule on an interval of length $s$ and $b$ for
its price in these units. The parameters are
\[
 t=T+r,\quad q=t+d,\quad c=q+1,\quad s=c+T,\quad
 b=s-r=1+d+2T .
\]
Assume $T>0$, $r\ge0$ and $0\le d\le1$. We have $r=0$ at the first
application, and $r>0$ at the second. Use $n,o$ for the incoming
and outgoing degrees of $k$ and $U$ for its first trace.
Let $X=(t,q)$. For the integral bounds we need alternation
on $(0,s)^3$, the conditions
\begin{equation}\label{eq:face-weak}
 q\le U(x)\le c\ (x\in X),\qquad k(v,y,w)=1\ (t<v<s,\ y\in X,\ w>c),
\end{equation}
and that for $w>c$, $t+1<y<z<w$ we have $k(w,y,z)=1$.
For a globally alternating rule this last property follows from
weak response at $b$ on these entries alone. A zero would have incident sum at most
$2s-w-z<b$ since $w+z>2(t+1)\ge s+r$.
Set $A=\int_X(U-q)\le d$.

For a rule $j$ write $S_\tau(j;I)$ for its score restricted to
$I^3$, with adjacent mass integrated on $I^4$.
Set $S(w)=S_{1+d}(1-k;(t,w))$ and
\[
 \Phi(w)=(1+d)(w-t)^3/3-dh^3/3-(d-A)h^2/2,
 \quad h=w-c,\qquad \Delta(h)=S'(c+h)-\Phi'(c+h).
\]

We shall use the functions
\[
 b_*=\frac{d+1/4}{2+4d},\quad C(d)=\min\left\{b_*+b_*^2/2,\frac1{32}+\frac1{256d(1+2d)}\right\},
\]
where at $d=0$ we omit the second entry. Also write
\[
 V(d)=\left(\frac{(1-d)^3}{27}-\frac{d^2}4\right)_+ .
\]
Put
\[
 E(d)=\min_{\xi\in\{0,\,1/20\}}
 \frac{[V(d)+5\xi^2/9]^2}{2d+4(1-d)^2/9+20\xi/9}.
\]

\subsection{The low decisions and the score}
Here is a separate count used whenever the low decisions have
been determined, or imposed in a trial. Assume in addition that
\begin{equation}\label{eq:face-low}
 \begin{array}{ll}
 x<t:& k(x,y,v)=\1[y<q,\ v>U(y)],\\
 v<t:& k(x,y,v)=\1[y<t,\ x>t],\\
 x<q:& q\le U(x)\le c,\qquad U(x)=q\text{ for }x<t .
 \end{array}
\end{equation}
For a trial without global alternation we also specify that
$k(x,y,v)=1$ for $x,v>t$, $y<t$, and the incoming and outgoing
degrees on $G$ below are full and zero respectively. Under
alternation these facts follow from \eqref{eq:face-low} and the
definition of $U$. In trials $U$ on $X$ denotes the threshold
used in the low decisions.
Under \eqref{eq:face-low} put $L_0=s-t=1+d+T$,
$G=\{(i,j):i\in X,\ j>U(i)\}$, and $a=1-k$.
On $(t,s)$ the set $G$ lies in $X\times X^c$, has area
$d(L_0-d)-A$, and has degrees $n_{a}=0$, $o_a=L_0$
by the specified decisions.
The deletion identity is
\begin{equation}\label{eq:low-count}
 S_b(k;(r,s))=S(s)+\mathcal L(b,T),\qquad
 \mathcal L(w,v)=v[w^2(w-v)+v(v+d)(w-v-d)-vA+(w-v)^3].
\end{equation}
To verify it, subtract the pair integrands $n(b-o)$ of $k$ on $(r,s)$
and $(t,s)$ at $b$, extending by zero. The nonzero differences
are $L_0(U(j)-r)$ on $(r,t)\times(r,q)$,
$b^2$ on $(r,t)\times(q,s)$, and $Tb$ on $G$.
Indeed a removed last label contributes nothing above $t$ in
both coordinates, and a removed first label contributes precisely
on $G$. On $(t,s)$ complementing changes the price to
$2L_0-b=1+d$ and adds $(L_0-b)L_0^3$ to the score.
Integration proves \eqref{eq:low-count}.

\subsection{The face calculation}
We now return to the weaker assumptions \eqref{eq:face-weak}.
For $c<w<s$ put $I=(t,w)$, $J=(q,w)$ and $L=|J|=1+h$. For the complement
$a=1-k$ write $P_1,O,W_1$ for the sections with $w$ inserted
in the first, central and last positions. Use $R,C$ for row and
column integrals on $I$, and $N_I,Y_I$ for the two degrees of $a$
on $I$. Splitting each integral by the unique largest rank gives
absolute continuity and
\[
 S'(w)=\int_I\left[(1+d)R_O+(1+d-C_O)R_{P_1}
 +(1+d-R_O)C_{W_1}-R_{P_1Y_I}-C_{W_1 N_I}\right].
\]
The four negative terms correspond to the four positions of
the largest of four labels.

Keep the \emph{whole} column range in the central table
$\Omega=1-O$ on $J\times I$, including the band $X$.
Write $m$ for its row lengths and $n_0$ for its column lengths.
Their supports are terminal intervals of lengths $\alpha,\beta$.
Put $p=L-\alpha$ and
\[
 P(y)=R_{P_1}(y),\qquad k_1(y)=\int_J W_1(x,y)\,dx .
\]
Then $P\le L+d-\beta$, $k_1\le p$ by alternation.
Indeed a zero of the rule with first rank $w$ forces
the corresponding column of $\Omega$ to vanish, and similarly
with last rank $w$ for rows. Also
$\int_Jm=\int_I n_0=M\le\alpha\beta$.

Let $e(x)=|\{v\in X:U(v)>x\}|$ on $J$, so $\int_J e=A$
by the cap. With $e_w(y)=\int_X k(v,y,w)\,dv\le e(y)$ on $J$,
\eqref{eq:face-weak} gives
\[
 C_O=|I|-n_0,\qquad
 (R_O,C_{W_1})=
 \begin{cases}
 (|I|,0)&\text{on }X,\\
 (|I|-m,d-e_w+k_1)&\text{on }J .
 \end{cases}
\]
For $x\in J$, $N_I(x,y)\ge d-e(x)$ by counting first labels
in $X$. Hence $C_{W_1 N_I}\ge dk_1-\min(A,dk_1)$ on $J$.
Substitute and subtract $\Phi'=(1+d)|I|^2-h(dL-A)$.
Dropping $-me_w-h(e-e_w)$ and $-R_{P_1Y_I}$ yields
\begin{equation}\label{eq:face}
 \Delta(h)\le\int_I[(n_0-h)P-n_0]+\int_J H(m,k_1),
 \qquad H(m,k_1)=(m-h-d)k_1+\min(A,dk_1).
\end{equation}
This holds almost everywhere.

\subsection{Two extreme rows}
If $M=0$ then $\Delta\le0$. If $p\ge1$ then $n_0\le\alpha\le h$.
In this case $H\le m$ and $H\le m-\alpha$ for $m\ge h$.
Indeed $H\le p(m-h)_+$ suffices up to $m=L$.
From $L$ to $L+d$ use $H\le p(m-h-d)+A$, checking at
$m=L+d$ since $p\ge1$ and using $A\le d$.

Otherwise let $i=1-p>0$, so $\alpha=i+h$.
Take the chord in $n_0\in[0,\alpha]$ in \eqref{eq:face}
with $P\le L+d-\beta$. We obtain
\begin{equation}\label{eq:chord}
 \Delta(h)\le\int_J[(\sigma-1)m+H(m,k_1)],\qquad
 \sigma=(L+d-\beta)i/\alpha .
\end{equation}
The price of the band can be separated exactly. Put
$\theta=\min(1,A/(pd))$, with $\theta=1$ if $pd=0$. Then
\[
 \max_{0\le k_1\le p} H(m,k_1)
 = (1-\theta)p(m-h-d)_++\theta p(m-h)_+ .
\]
Indeed the two slopes in $k_1$ are $m-h$ and $m-h-d$, in that
order. This convex function of $m$ vanishes at zero. In \eqref{eq:chord} we may
decrease $\beta$ to the actual length $m$ in each row. Thus
$\alpha$ times the row integrand is at most
\begin{equation}\label{eq:rows}
 (1-\theta)S_0+\theta S_1,\qquad
 S_j=i m(d-m)-phm+\alpha p(m-h-(1-j)d)_+ .
\end{equation}
Any uniform nonnegative bound applies directly to $\Delta$,
since the nonzero rows have total length $\alpha$.

For $m\le h$ both are at most $d^2/4$. For $m\ge h$,
\[
 4S_1-d^2=
 p[d+1/4-(2+4d)h-(p-1/2+d-2h)^2]-i(2m-d-p)^2 .
\]
In particular $S_0\le S_1\le d^2/4$ once $h\ge b_*$.
If $m\le h+d$ then $S_0\le d^2/4$.
Otherwise, writing $x=m-h-d$, we have
\begin{equation}\label{eq:cubic-face}
 S_0=ix(1-d-2h-i-x)-h(h+d)
 \le (1-d-2h)_+^3/27-h(h+d)
\end{equation}
by the arithmetic-geometric mean inequality when the third factor
is positive. The function on the right has second derivative at most
$-10/9$ and initial slope $-d-2(1-d)^2/9$. Thus
\[
 S_0\le d^2/4+\big[V(d)+5\xi^2/9-(d+2(1-d)^2/9+10\xi/9)h\big]_+
\]
by bounding $-5h^2/9$ by its tangent at $\xi$. The last term
integrates to at most $E(d)$ on choosing the better $\xi$.

It remains to pay for the weight $\theta$ given to $S_1$.
Up to $b_*$, one can add either
\[
 (1+h)A\qquad\text{or}\qquad
 \frac A{4d}[d+1/4-(2+4d)h]_+
\]
to the preceding bound, omitting the second option at $d=0$.
Indeed $\theta(S_1-S_0)\le\alpha p\theta d\le (1+h)A$,
and the second option uses the completed square and $\theta p\le A/d$.
Integrating the two bounds separately gives
\begin{equation}\label{eq:ordinary}
 \int_0^T\Delta\le Td^2/4+C(d)A+E(d).
\end{equation}
All such integrals stop at $T$ if a cutoff exceeds $T$.
At the first scale we use the simpler estimate
$E(d)\le.045(.28-d)_+^2$.
Indeed $V(d)\le .14(.28-d)_+$, by dropping the positive cubic
term in the difference on $[0,.28]$ and checking the resulting
quadratic, then using monotonicity. For $\xi=0$ the denominator is at least $4/9$.
\subsection{An earlier face pays for a later one}
We refine the bound on the first integral of \eqref{eq:face}.
Put $b(h)=\min(d,\beta)$ on every regular face and $b(h)=0$
for $h<0$.
Take $M>0$ and $i=1-p>0$, as otherwise $\Delta\le0$.
The chord in $n_0$ gives
\[
 -n_0+(n_0-h)P\le (n_0/\alpha)\{i(P-1-h)-ph\}.
\]
For $s'=w-y$, a positive contribution from $n_0(P-1-h)_+$
requires $0<s'<\beta<d$, so $y>c-d=t+1$.
Thus $k(w,y,z)=1$ for almost every $z\ge y$ by our hypothesis.
For $q<z<y$, a zero at $(w,y,z)$ forces the column $z$ of
$k(\cdot,y,\cdot)$ to vanish below $y$. Thus
$P(y)\le y-t-b(h-s')$, since the last $b(h-s')$ of the earlier
support fits inside $(q,y)$ if $y>c$. The bound for $y<c$
uses just the previous observation. These section comparisons
hold almost everywhere by Fubini.
Combining with $P\le1+h+d-\beta$ and $n_0/\alpha\le1$
we get
\begin{align}
 \Delta(h)&\le i L_h-\frac{ph+i(\beta-d)_+}{\alpha}M
                     +\int_J H(m,k_1),\label{eq:moving-lag}\\
 L_h&=\int_0^{b(h)}[d-\max\{b(h),s'+b(h-s')\}]_+\,ds'.\notag
\end{align}
Here $L_h=0$ if $\beta\ge d$.

\emph{Averaging.}
With $a=3d/4$ we claim
\begin{equation}\label{eq:moving-average}
 \int_0^T L_h\,dh\le3Td^2/16+3d^3/128 .
\end{equation}
Indeed, with $x=b(h)$, $0<s<x$ and $y=b(h-s)$ one has
\[
 [d-\max\{x,s+y\}]_+\le d-x-\tfrac23(a-x)_++\tfrac23(a-s-y)_+,
\]
since the loss from $d-x$ is $\min\{d-x,(s+y-x)_+\}$.
Use this estimate for $s<h$ and $d-x$ for $s>h$. Since
$x(d-x)-\tfrac23x(a-x)_+\le3d^2/16-(a-x)_+^2/3$
with equality for $x\le a$, integration gives
\[
 L_h\le 3d^2/16-(a-x)_+^2/3
          +\tfrac23\int_0^h (a-s-b(h-s))_+\,ds
          +\tfrac23(x-h)_+(a-x)_+ .
\]
By Tonelli the integral term contributes at most
$\int_0^T (a-b(t))_+^2/3\,dt$.
The last term is at most $(a-h)_+^2/6$, with integral at most
$a^3/18=3d^3/128$. We may restart this proof on any $[v,T]$,
setting earlier values of $b$ to zero, which can only increase $L_h$.

\paragraph{Saving at the upper end.}
For $h\ge.185$ we have $\Delta(h)\le L_h+(A/d)(d-h)_+$,
with the second term zero at $d=0$. Indeed by \eqref{eq:moving-lag}
we can use \eqref{eq:rows} after adding $L_h$ and replacing
$S_j$ by $S_j^-=S_j-i m(d-m)_+$. This is clear since
$(\beta-d)_+\ge(m-d)_+$.
Now $S_0^-\le0$ by \eqref{eq:cubic-face}, as
$(1-.37)^3/27<.185^2$, and $S_1^-\le0$ for $m\le h$.
For $m\ge h$ put $x=(m-\max(d,h))_+$. Then
\begin{align*}
 S_1^-&=i[p(m-h)-m(m-d)_+]-ph^2\\
 &\le i[p(d-h)_+-h(h-d)_+]+i x(p-h-x)-ph^2,\\
 i x(p-h-x)&\le i(p-h)_+^2/4\le p(1-h)_+^3/16\le ph^2 .
\end{align*}
Here we expanded about $\max(d,h)$, using $m\le d$ directly.
The last line uses $i(p-h)_+\le(1-h)_+^2/4$,
$(p-h)_+\le p(1-h)_+$ and $.815^3<16\cdot .185^2$.
Now use $\theta p\le A/d$ when $d>0$.
Consequently for $v\ge.185$ we may subtract
\begin{equation}\label{eq:saving}
 L(v):=(T-v-3d/8)_+d^2/16
\end{equation}
from the right side of \eqref{eq:ordinary} if we also add
$A(d-v)_+^2/(2d)$, taken as zero at $d=0$.
Use \eqref{eq:ordinary} to height $v$ and restart the average there
when $T-v>3d/8$.

\paragraph{A long band.}
For $.65\le d\le1$ and $u=A/d\le.105$ we have
\[
 \int_0^T\Delta\le3Td^2/16+3d^3/128+.055A .
\]

In the averaging calculation put $z=(a-x)_+$ and write
\[
 K=\tfrac23\int_0^h(a-s-b(h-s))_+\,ds,\quad
 F=x(d-x)-\tfrac23\min(x,h)z,\quad W=3d^2/16-z^2/3+(a-h)_+^2/6 .
\]
Thus $L_h\le K+F\le K+W$. It suffices to bound $\Delta$ by
$K+W+u[(.3-h)(.675+h)]_+$, since the extra term integrates to at
most $279u/8000\le.055A$. We may take $M>0$ and $p<1$ as $W\ge0$.

For $\beta\ge d$ use $S_j^-$ above. We have $S_0^-\le(1-d)^3/27$
by \eqref{eq:cubic-face} and $S_1^-\le pd$. Indeed for $m\ge h$,
putting $v=(m-d)_+$ gives $S_1^-\le i[pd+v(p-v)]\le ip(d+p/4)\le pd$.
Thus $\Delta\le(1-d)^3/27+ud\le3d^2/16=W-(a-h)_+^2/6$.

For $x=\beta<d$ use $iL_h$ in \eqref{eq:moving-lag} since
$n_0/\alpha\le1$. With $\ell=\min(p,u)$ we have
$H\le\ell(m-h)_+$ and
$-phm+\alpha H\le\ell(x-h-h^2)_+$ as $m\le x$.
Hence
\[
 \Delta\le(1-p)L_h+\ell(x-h-h^2)_+
 \le K+\max\{F,(1-u)F+u(x-h-h^2)\}.
\]
The second entry is at most $W$ for $x\le h$ and decreases in $x$
for $x\ge\max(a,h)$, where $W$ is constant. For $h\le x\le a$ set
$y=x-(a+h)/2$. Then $F-W=-2y^2/3$ and the second entry minus $W$ is
\[
 u\left[\frac{d(24-15d)}{64}-\left(\frac12-\frac d8\right)h
 -\frac{13h^2}{12}+\left(1-\frac d4+\frac h3\right)y\right]
 -(2/3-u)y^2.
\]
Since $0\le1-d/4+h/3\le1$, completing the square costs at most
$u^2/[4(2/3-u)]\le u/20$. Thus the difference is at most
$u(1/5-3h/8-h^2)\le u(.3-h)(.675+h)$, as required.

\subsection{One marked label and the missing triangle}
The rest of the appendix is for the second application only.
Here assume alternation and weak response at price $b$ on
the full interval. The gain in \eqref{eq:saving} is small when
the cuts are close.
A local test will help in precisely this case. Suppose that
$x<q$ and an interval $D_x\subset(q,c)$ of positive length
are such that, for $y\in D_x$,
\[
 Y_y=o(x,y)>0,\qquad \theta_y=s-n(x,y)>0 .
\]
Then $Y_y\le 1+T$. Indeed a one at $(x,y,v)$ with $v<q$
would have incident sum at least $2s-x-v>b$ since $x+v<2q\le s+r$.
We assume $\theta_y\ge r$.
We shall use the following changes whenever they are allowed by
optimality. For clarity, write $P,C,W$ for the three sections
with $x$ in first, central and last position. Their contribution
with one occurrence of the marked label is
\begin{align*}
 &\iint[P(i,j)(b-o(i,j))+W(i,j)(b-n(i,j))+bC(i,j)]\,di\,dj\\
 &\hspace{9mm}-\iint C(i,j)[\mathrm{row}_P(j)+\mathrm{col}_W(i)]\,di\,dj .
\end{align*}
For each of our measurable changes the increment must be
nonpositive for almost every such $x$. Indeed apply the changes
on a small measurable set of marks, leaving triples with multiple
marks untouched. Contributions from words with at least two
marks are quadratic in the size of the set. A positive gain
bounded away from zero would thus persist on a sufficiently small
subset. Use countably many tests if a limit in a parameter is taken.

Suppose erasing $W(i,v)$ on $i<t,\ v<e$, for $0<e\le q$,
costs at most $eC_x$. This leaves the new column lengths
$n'(v,x)\le s-t$ for $v<e$. Fill also the missing entries
$C(v,y)$ with $v<e$, $y\in D_x$, $Y_y<T$, keeping $P$ unchanged.
Each addition earns at least $T-Y_y$. The missing interval is
initial, hence
\[
 \int_{D_x}\min(e,\theta_y)(T-Y_y)_+\,dy\le eC_x,\qquad
 \int_{D_x}(T-Y_y)_+\,dy\le C_x ,
\]
where the second inequality uses bounded convergence after
division by $e$ as $e\downarrow0$.
Now take $e=q$ and follow the erasure by a different change.
For each $y\in D_x$ fill the entire column $C(\cdot,y)$
and empty the row $P(y,\cdot)$. The gain per $y$ over the
post-erasure value is exactly
\[
 \mathcal C_y-(\theta_y-r)Y_y+
 \int_0^{\theta_y}(b-n'(v,x))\,dv,\qquad
 \mathcal C_y=\int_{s-Y_y}^s o(y,z)\,dz .
\]
These gains add because each row interacts only with its matching
column. For $v>q$ the peak test already gives $n'(v,x)\le s-t$.
Also $n'(v,x)\le n(x,y)$ there by alternation.
Thus the integral is at least
$T\theta_y+(\theta_y-q)_+(\theta_y-t)_+$.
When $\theta_y\le q$ use $q-\theta_y\le q-r$, and otherwise
complete the square in $\theta_y-q$. Combining the tests gives
\begin{equation}\label{eq:mark}
 \int_{D_x}\{\mathcal C_y-(q-r)Y_y+qT-(Y_y-q+r)_+^2/4\}\,dy
 \le (2q-r) C_x .
\end{equation}

On the face $w=c+h$, let $l(z,h)$ be the fraction of $y\in D_x$
such that $s-Y_y<z<w$ and $k(y,z,w)=0$. This is supported on
$z\in J=(q,w)$. The region $c<w<s$, $s-Y_y<z<w$ has area
at least $T(Y_y-T)+T^2/2$. This is exact for $Y_y\ge T$, and
otherwise the area is $Y_y^2/2$. Its ones contribute to $\mathcal C_y$.
Average in $y$, apply \eqref{eq:mark}, and use
$d v+(v-d)_+^2/4\le(1+d)^2/4$ at $v=Y_y-T\le1$.
Since $\int_0^{.2}(1+h)\,dh=.22$, we obtain
\begin{equation}\label{eq:triangle}
 R_*\le U_*(d)+\frac{(2q-r)C_x}{|D_x|}
       +\int_{\min(.2,T)}^T\!\int_J l(z,h)\,dz\,dh ,
\end{equation}
where $R_*=T^2/2+rT$ and $U_*(d)=(1+d)^2/4+.22$.

\begin{lemma}[Cost of the missing triangle]\label{lem:charge}
Let $0\le d\le.185$, $\mu=1/24$ and $\lambda=\mu(3/16-d/2)$.
Suppose \eqref{eq:triangle} holds and $e\ge0$ satisfies, for $m<h$ and $h\ge.2$,
\begin{equation}\label{eq:shortfall}
 H(m,k_1)+\lambda l\le [\lambda-\mu(h-m)]_++e(z,h) .
\end{equation}
Then
\begin{equation}\label{eq:integral}
\begin{split}
 \int_0^T\Delta\le{}&
 Td^2/4+C(d)A+E(d)-L(.28)+(T-.2)_+\lambda^2/4\\
 &+\lambda\big[U_*(d)-R_*+(2q-r)C_x/|D_x|\big]+\iint e .
\end{split}
\end{equation}
\end{lemma}
 
\begin{proof}
For $.2\le h<T$ we claim
\begin{equation}\label{eq:charged}
 \Delta(h)+\int_J(\lambda l-e)\le d^2/4+\lambda^2/4 ,
\end{equation}
and for $h\ge.28$ we may replace $d^2/4$ by $L_h$.
Put $a(j)=[\lambda-\mu(h-j)]_+\le\mu j$ for $0\le j\le h$.
Thus rows with $m=0$ contribute at most zero. If $p\ge1$
the first integral of \eqref{eq:face} is at most $-M$.
Use $a(m)\le m$ for $m<h$ and $H\le m-\alpha$ otherwise,
giving at most $\alpha(\lambda-\alpha)_+\le\lambda^2/4$.

For $p<1$ put $j=\min(m,h)$. The charged row of \eqref{eq:chord}
multiplied by $\alpha$ is at most
\[
 i[j(d-j)+(1+h)a(j)] .
\]
Indeed for $m<h$ use $\alpha=i(1+h)+ph$ and $a(m)\le m$.
For $m\ge h$ use the bound for $S_1^-=S_1$ above, since
$(1-h)_+^3/16+h\lambda\le h^2$ from $h=.2$ onwards.
When $a(j)>0$, completing the square bounds the bracket by
\[
 d^2/4+(1+h)[\lambda-\mu(h-d/2-(1+h)\mu/4)]\le d^2/4,
\]
as $h-(1+h)\mu/4\ge3/16$. For $h\ge.28$ the active bracket
is even nonpositive, since $j_0=h-3/16+d/2\ge\max\{d,(1+h)\mu\}$
and $(1+h)a(j)=(1+h)\mu(j-j_0)\le j(j-d)$.
If $a(j)=0$ then $j=m$ and the row bound is at most $i m(d-m)_+$.
Thus at these heights we may subtract $i m(d-m)_+$ from
every row bound and add $L_h$ once, as in \eqref{eq:moving-lag}.

Finally use \eqref{eq:ordinary} up to $.2$ (here $b_*<.2$),
then \eqref{eq:charged}, saving $L(.28)$ when positive by
\eqref{eq:moving-average}. Apply \eqref{eq:triangle}.
\end{proof}

\section{From the original optimum to the enlarged problem}\label{sec:first}
We prove Proposition~\ref{prop:entry}. Take the rule of
Lemma~\ref{lem:preliminary} and use units of $u$ throughout.
In this appendix $T,Q$ denote the two cuts and the letter $Q$ by
itself does not denote the polynomial $Q_\eta(N)$.
Thus
\[
  N=1/u,\quad (T,Q)=(t/u,q/u),\quad d=Q-T,\quad
 y=d/2,\quad v=(N-1)/2,\quad (T,Q)=(v-y,v+y) .
\]
We have $2.38<N<3.94$, $.69<v<1.47$ and $0\le d\le1$.
Write $X=(T,Q)$, $c=Q+1$. As in Section~\ref{sec:calculus}
write $A,B,O,\pi$ for the areas, overflow and overlap, now
in the new units. In particular $O$ is an area while $\pi$
is a volume. Set
\[
 A' = A-O,\quad B'=B-O,\quad A_0=\int_0^T(U-Q),\qquad
 A_X=\int_X\min(U-Q,1),\quad O_X=\int_X(U-c)_+.
\]
Thus $A=A_0+A_X+O_X$. Put
\[
 D=D_\kappa(N),\quad D_k(n)=(n-1)^2/4-kn^3,\quad
 g=.035366,\qquad 0\le D\le D_g(N)<.052 .
\]
The lower bound follows from the lemma and the upper by the
tangent at $3.27$, since $D_g''<0$ here.

\subsection{The cost of deleting the low interval}
Let $S(h)$ be the score of the complement on $(T,c+h)$ at
price $1+d$. Let $\mathcal L_0$ denote the polynomial
in \eqref{eq:low-count} with area set to zero.
We claim that
\begin{equation}\label{eq:first-delete}
 S(T)+\mathcal L_0(N,T)\ge(3+\kappa)N^4/8+
 T^2(A_X+O_X)-\ell,\qquad \ell=A_0B+T\pi .
\end{equation}
Apply Lemma~\ref{lem:delete} and rescale. The marked contribution is
$T(N^3+TQ-TA-QB+\pi)$ by \eqref{eq:j}. For $x,y<T$, try incoming
$(V(x),N)$ and outgoing $(U(y),N)$ at the pair $(x,y)$.
Both expenses vanish, so the integrated payoff is at least
$T^2N^2-(T^2+B)(TQ+A_0)$.
Subtract $T(N-T)^3$ for complementation on the remaining cube.
Collecting terms gives \eqref{eq:first-delete}.

We bound $\ell$ in terms of $D$ in both cases of
Lemma~\ref{lem:preliminary}.

\paragraph{Case \ref{it:short}.}
Here $d\le.052T<.077$, $T\ge v/1.026$,
$A'/Q+B'/T<.048$ and $D\ge .976(TA'+QB')$.
By clipping, $O\le A'B'$ and $\pi\le A'B'+2vO$.
Since $A'+B'<.048Q<.073$, we have
$AB\le(1+A')(1+B')A'B'\le1.08A'B'$. Hence
\[
 \ell\le(1.08+T+2vT)A'B'
 \le\frac{1.08/T^2+1/T+2.052}{4\cdot .976^2}D^2.
\]
The coefficient is below $1.61$ and below $1.14,1$ for
$v\ge1,1.25$ respectively. Also $O_X\le .048T A_X$
by the pointwise bound in Lemma~\ref{lem:clip}.

\paragraph{Case \ref{it:long}.}
Now $O=0$. Let $W,Z$ be the two lengths $w,z$ in the lemma,
in our new units. Then $W+Z=2v$ and
\begin{equation}\label{eq:first-areas}
 D\ge(Z-v)^2+WZ A/Q+(Z-A)B,\qquad
 A<.046 Q,\qquad Z>A .
\end{equation}
Thus $WZ\ge\kappa N^3\ge27\kappa v^2>.954v^2$
by the arithmetic-geometric mean inequality. Since $27g=.954882$,
we have $\sqrt D<.213v$, $Q<1.725v$ and $2Q\sqrt D<WZ$.
Consequently
\[
 A\le Q[D-(Z-v)^2]/(WZ)\le\sqrt D-|Z-v|,\qquad
 Z-A\ge v-\sqrt D>.787v .
\]
Since $A_0\le TA/Q$ by monotonicity and $\pi\le AB$, we have
\begin{equation}\label{eq:ell-bound}
 \ell\le T(1+1/Q)AB
 \le\frac{T(1+Q)D^2}{4WZ(Z-A)}
 \le\frac{[v(v+1)-d(2+d)/4]D^2}{3v^3}.
\end{equation}
The coefficient is below $1.2$ and at most $2/3$ for $v\ge1$.

\subsection{Changing all the defective pairs at once}
Consider $I=(T,c+h)$ of length $L=1+h+d$, $0<h\le T$.
For $(x,y)$ in $X\times(Q,c+h)$ with $y>U(x)$, all incoming
labels give one and all outgoing labels give zero by the bottom
balance and the trace.
We can impose the same decisions at any subset of the remaining
pairs, at a cost in $S(h)$ per unit of area of at most
\begin{equation}\label{eq:reset-cost}
 C_h=h(1+h)+(1+d)^2/4 .
\end{equation}
Indeed this cost is the same as for the original rule restricted
to $I$ at price $2L-(1+d)=L+h$. At a pair write $e$ for
the omitted length of incoming labels and $Y$ for the outgoing
length. Here $Y\le1+h$. Indeed let $z<Q$, so that $x,z<Q<y$.
If $(x,y,z)$ were a one, alternation would give ones at $(v,x,y)$
for all $v\ge x$ and at $(y,z,w)$ for all $w\ge z$. The incoming
degree at $(x,y)$ would be at least $N-x$ and the outgoing degree
at $(y,z)$ at least $N-z$, with incident sum at least $2N-x-z>N$
because $x+z<2Q\le N$ for $d\le1$. This contradicts
\eqref{eq:response}, whose price is $N$ in the present units.
For $v>x$ the
restricted incoming degree at $(v,x)$ is at most that at
$(x,y)$, namely $L-e$. At least $(e-d)_+$ of the omissions
satisfy $v>x$. Thus the advantage \eqref{eq:reset} over the
proposed sections is at most
\[
 (h+e)Y-he-e(e-d)_+\le h(1+h)+e(1+d-e)\le C_h .
\]
The cost integrates exactly. Marked pairs cannot be consecutive.
When both ends of a quadruple are marked, the first bit with two
outer labels in $X$ and center above $Q$ stays zero by the same
peak test. In the same way, any entry that enters the restricted
incoming degrees at one marked pair and is changed by another mark
has both outer labels in $X$ and center above $Q$. It is zero
before and after the change. The restricted outgoing degrees are not
affected, since the outgoing set lies above $Q$.

First use this change at $h=T$ only for pairs above the cap,
$y>c$, of defective area $O_X$. This fills the entire
$I\times X\times(c,N)$ and empties $X\times(c,N)\times I$.
Extend this convention to the full cube by replacing $I$ by
$(0,N)$ and $X$ by $(0,Q)$ in those two boxes. This preserves
alternation. Only the restriction to $I^3$ enters the score.
For $x\in X$, $w>c$ the new center threshold is
$\min(c,\max(Q,F(x,w)))$, so the new trace on $X$ is $\min(U,c)$.
The entries needed for the moving comparison at
$w>c$, $T+1<y<z<w$ have not changed. Hence we have all
the hypotheses for the integral bounds of Appendix~\ref{sec:faces}.

Write $S(h)$ from now on for the score of the new complement on
$(T,c+h)$ and put $R=(T+.30)O_X$. Thus \eqref{eq:first-delete}
holds with $T^2(A_X+O_X)$ replaced by $T^2 A_X-R$. Indeed the
reset costs at most $C_TO_X$, and $C_T\le T^2+T+.30$ whenever
$O_X>0$. For then we are in case~\ref{it:short}, as $O=0$ in
case~\ref{it:long}, so that $d<.077$ and $(1+d)^2/4<.30$.
In Appendix~\ref{sec:faces} use $s=b=N$, $r=0$, cuts $T,Q$,
area $A_X$. Then $S'(h)=\Phi_d'(h)+hA_X+\Delta(h)$ with
$\Phi_d$ from Section~\ref{sec:strips}.
Set $H_4(x)=((1+2x)^4-1)/8$ and $G(x)=gH_4(x)-x^3/3$.
Since $S(0)\le(3+\kappa)(1+d)^4/8$, integration gives
\begin{equation}\label{eq:first-floor}
 G(v)-gH_4(y)+vy^2-2y^3/3+T^2 A_X/2
 \le \ell+R+\int_0^T\Delta .
\end{equation}
Indeed expand with $N=1+2v$, $T=v-y$ and decrease $\kappa$
to $g$ in $\kappa[H_4(v)-H_4(y)]$.

\subsection{Returning a trial}
Appendix~\ref{sec:wide} uses \eqref{eq:first-floor} to prove
$d<.17$. For these gaps use the ordinary bound \eqref{eq:ordinary}.
Here $T>.605$ and $T^2/2-.048T(T+.30)>.15$, while
$C(d)<.142$ by switching entries at $.034$.
Since $R\le.048T(T+.30)A_X$, we get $T^2 A_X/2\ge R+C(d)A_X$.
 Consequently
\[
 G(v)\le\ell+G(y)+.045(.28-2y)^2<\ell+.00421 ,
\]
using convexity and the endpoints $0,.085$ for the last two terms.
But $G'(v)=-D_g(1+2v)$, so $G$ decreases from $v$ through $1.25$
if $v\le1.25$. Indeed $D_g$ is concave on $[N,3.5]$, with
$D_g(N)\ge D\ge0$ and $D_g(3.5)>.046$.
For $v\le1$ we have $G(v)\ge G(1)>.02032$, while
$\ell\le1.61\cdot.052^2$. From $1$ to $1.25$ we have
$G(v)\ge G(1.25)>.00792$, while $\ell\le1.14\cdot.052^2$.
Both are impossible.

Thus $v>1.25$, $T>1.165$. Put $a=.185$.
By \eqref{eq:moving-average} and the bound on $\Delta$ above
\eqref{eq:saving}, applied from $a>d$ to $T$,
\[
 S(T)-S(a)\le \Phi_d(T)-\Phi_d(a)
 +(T^2-a^2)A_X/2+3(T-a)d^2/16+3d^3/128 .
\]
At height $a$ use \eqref{eq:reset-cost} again for the remaining
pairs, of area $A_X$. The first reset has preserved the peak
zeros used in that estimate. Reflect and complement this last
cube to obtain a trial for \eqref{eq:relax}, with $z=d$.
By \eqref{eq:first-delete} with the first reset and the formula
for $W_\kappa$ we get
\[
 W_\kappa\ge [(T^2+a^2)/2-C_a]A_X-R-\ell+d^3/640
 \ge -\ell+d^3/640 ,
\]
since $T^2/2-.048T(T+.30)>.59>C_a$.

Finally increase $N$ to $N+4D$, keeping this trial fixed.
Let $n_0\ge N$ be the upper zero of $D_\kappa$, which is below
$3.94$ by substitution. Since $D_\kappa$ is concave here,
its derivative up to $n_0$ is at least
\[
 D_\kappa'(n_0)=-\frac{(n_0-1)(n_0-3)}{4n_0}>-.176.
\]
Thus $N+4D\le n_0$. Since $Q_\kappa'=-D_\kappa/2$,
the gain is at least
\[
 2D^2-4\cdot.176D^2-Dd^2/8 .
\]
This covers $\ell-d^3/640$. Indeed $\ell\le D^2$ in
case~\ref{it:short}, and $\ell\le2D^2/3$ in case~\ref{it:long}.
Completing the square in $D$ gives the assertion since
$.077<.4\cdot.296$ and $.17<.4(1.296-2/3)$.
This proves Proposition~\ref{prop:entry}.

\section{Excluding a large first gap}\label{sec:wide}
Keep the notation of Appendix~\ref{sec:first}. Suppose $.17\le d\le1$,
so we are in case~\ref{it:long}, $O=R=0$.
Put $D_0(v)=D_g(1+2v)$ and $R(d)=G(d/2)$. We now use $R$ only
for this function. The ordinary bound \eqref{eq:ordinary} in
\eqref{eq:first-floor} gives
\[
 0\ge G(v)-\ell-R(d)-E(d)+(T^2/2-C(d))A_X .
\]
We have $C\le.049$ by its second entry, $E\le.00031$ using
$\xi=0$ at $.17$, and $E=0$ above $.25$.
Using \eqref{eq:saving} with starting height $.185$ adds at least
\[
 (v-.185-7d/8)d^2/16-(d-.185)_+^2A_X/(2d)
\]
to the right hand side. For $d\ge.65$ we can instead use the
long band estimate in Appendix~\ref{sec:faces}, adding
$(v-7d/8)d^2/16$, removing $E$ and replacing $C$ by $.055$.
Indeed $A_X/d<.105$. For $v\le1.15$ use $A<.046 Q$,
and above that use $A\le .052 Q/(.954v^2)$
from \eqref{eq:first-areas}. Both upper bounds on the respective
ranges are largest at $v=1.15,\ d=.65$.

\paragraph{The range $v\ge1$.}
Use the saving for $d<.65$, and the long band estimate otherwise.
The coefficient of $A_X$ is nonnegative, since in the first case
$T^2/2\ge .675^2/2>.049+.465^2/1.3$ and in the second
$T^2/2\ge 1/8$.
We claim
\begin{equation}\label{eq:Gshape}
 G(v)-\ell\ge .00203+.075(1.46-v)_+^2 .
\end{equation}
By \eqref{eq:ell-bound}, $\ell\le 2D_0(v)^2/3$.
For $1\le v\le1.46$ put $x=1.46-v$. Expanding gives
\[
 \begin{split}
 D_0(v)&\le .0013+x(.341-.53x),\\
 G(v)&\ge .00205+.00128x+x^2(.17-.222x+.07x^2).
 \end{split}
\]
Here the quadratic and cubic coefficients of $D_0$ are
$-.66361664$ and $.282928$, and $x\le.46$. Subtracting
$2D_0(v)^2/3$ gives \eqref{eq:Gshape} since
\[
 .17-.222x+.07x^2-\tfrac23(.341-.53x)^2>.075
\]
by concavity and the endpoints, with positive linear surplus.
For admissible $v$ in $[1.46,1.47]$ we have
$0\le D\le D_0(v)\le D_0(1.46)<.0013$
and $G(v)\ge G(1.46)-.000013>.00204$.
The bound on $G$ alone holds throughout $[1,1.47]$, even
when $D_0(v)<0$.

Put $b=.185$ for $d<.65$, $b=0$ otherwise.
Completing the square in $(1.46-v)_+$ leaves
\[
 0\ge p_b(d)-E(d),\qquad
 p_b(d)=.00203-R(d)+(1.46-b-7d/8)d^2/16-5d^4/384 .
\]
Both polynomials have negative third derivative. For $p=p_{.185}$
we have $p''(.25)>.04$, $p(.21)>.00034$ and $|p'(.21)|<.00007$.
The tangent at $.21$ gives $p>.00033$ on $[.17,.25]$.
On $[.25,.65]$, $p'(.25)>0$ and $p'$ is concave, so the minimum is
at an endpoint, both above $.00038$. On $[.65,1]$, $p_0$ is concave
since $p_0''(.65)<0$, and both endpoints exceed $.0009$.
This contradicts the bound for $E$.

\paragraph{The range $v\le1$.}
Here $D_0$ is increasing and $G(v)\ge G(1)>.02032$.
For $d\le.65$ use the ordinary bound. Its area coefficient is positive
as $T\ge.365$, and \eqref{eq:ell-bound} gives $\ell<.0014$
by $D\le.045118v^2$. Since $(1+d)^3\ge8d^2$ on $[0,1]$,
$R$ is increasing with $R(.65)<.017$, which suffices.

For $d\ge.65$ combine the ordinary and long band bounds to obtain
\begin{gather*}
 0\ge G(v)-\ell-J_v(d)-.064[.055-(v-.5)^2/2]_+,\\
 J_v(d)=R(d)-(v-7d/8)_+d^2/16 .
\end{gather*}
Indeed take the long band bound for $v\ge7d/8$ and otherwise
use $C\le.055$. The last loss vanishes for $v\ge7/8$, and
otherwise $A_X\le.046Q<.064$.
On $[.65,1]$ we have $J_v'(d)>.001$ on both pieces.
For the ordinary piece use $R'(d)\ge(4g-1/8)d^2$, and on the other use
\[
 J_v'(d)=g(1+d)^3/2+5d^2/128-vd/8,\qquad
 (1+d)^3\ge27d/4 .
\]
Meanwhile \eqref{eq:ell-bound} gives $\ell\le .46D_0(v)^2+.001(1-d)$
because $D_0(v)^2/(3v^3)<.001$ and
$1.38v^3-v^2-v+.75>0$ by its tangent at $.8$.
Thus it suffices to show
\[
 K(v):=G(v)-.46D_0(v)^2-R(1)+(v-7/8)_+/16
            -.064[.055-(v-.5)^2/2]_+>0 .
\]
On $[.69,7/8]$, $K$ is concave. Indeed $D_0'\ge.145$, $D_0\le.031$,
$-.335\le D_0''<0$, so each smooth branch has second derivative
at most $-.145+.92(.031)(.335)+.064<0$, and $K$ is their minimum.
On $[7/8,1]$, $K'\ge1/16-.046(1+.92\cdot.146)>0$.
Finally $K(.69)>.0009$ and $K(7/8)>.000038$ by direct substitution,
a contradiction. This proves $d<.17$, as required.

\section{The initial interval at a face}\label{sec:initial-face}
The following argument determines both outer sections of an
optimizer on an initial interval. It includes the case of an empty
band. Take
\[
 a>0,\quad z\ge0,\quad c=a+z,\quad s=1+a,\quad L=1+c,\quad
 J=(0,s),\quad X=(s,L).
\]
In this section $*$ means $(0,L)$. Let $k$ be an alternating
rule maximizing the score at price $1+z$ subject only to
$k(X,J,*)=1$ and $k(*,X,J)=0$. Write
\[
 r(x,y)=\int_J k(v,x,y)\dd v,\qquad d(x,y)=\int_* k(x,y,v)\dd v.
\]
The prescription on $X\times J$ accounts for $z$ of the
incoming degree, lowering the price on free pairs to one.
In each application we verify the following hypotheses.
\begin{itemize}
\item On $J\times J\times *$ and $J\times X\times X$ we have
\begin{equation}\label{eq:band-test}
 k(x,y,v)=1\quad\Longleftrightarrow\quad r(x,y)+d(y,v)<1
\end{equation}
without ties. For $X^3$ use the full incoming length and price
$1+z$.
\item At a pair $(x,y)$ with $x\in J$ the free sections
$P\subset J$ and $R\subset *$ maximize
\begin{equation}\label{eq:free-pay}
 |P|+|R|-|P||R|-\int_P r(v,x)\dd v-\int_R d(y,w)\dd w ,
\end{equation}
where $R\subset X$ if $y\in X$. This holds also for limiting
sections at zero since the charges converge in $L^1$.
\item The score difference of any two optimizers subject to
the prescriptions, even without alternation,
has zero derivative under uniform addition of mass on any
initial subinterval of $J$, keeping the price fixed.
\end{itemize}

Here is the form of the reset we use. At pairs $(x,y)$ with
$x$ in an initial interval and $y$ above it in $J$, suppose
$(0+,y)$ has all incoming and no outgoing labels. If on the
incoming omissions $r(v,x)=r(v,0+)\le1-\delta$ with $\delta>0$,
the same choice ties at $(x,y)$, since the advantage
\eqref{eq:reset} of the actual sections is unchanged at the limit.
If the outgoing set misses the initial interval, resetting the
pairs has exactly the integrated difference, even under reweighting.
Consecutive marked pairs cannot occur, and with both ends marked
the first bit stays zero. Thus both rules are optimal.
If the added ranks lie in the initial interval and contribute
zero to $r(v,x)$ on the omissions,
Lemma~\ref{lem:reset} shows that these pairs already have the
limiting sections. The argument also works with the two roles
exchanged, using $d(x,w)=d(0+,w)$ on the outgoing omissions at
$(v,x)$ and the added ranks in the last position.

\subsection{The two cuts}
Write $\Omega=\{(v,w)\in J\times *:k(v,0+,w)=0\}$, with row
and column lengths $m(v),n(w)$ supported on initial intervals
of lengths $\alpha,\beta$. Write $r_0(v)=r(v,0+)$,
$d_0(w)=d(0+,w)$. Then
\[
 d(v,0+)=L-m(v),\quad r(0+,w)=s-n(w),\qquad
 r_0\le s-\alpha,\quad d_0\le L-\beta .
\]
Indeed a one with last rank at zero requires a full row of the
limiting one table, and similarly for the first rank.
Assume $|\Omega|>0$ and
\begin{equation}\label{eq:face-stop}
 0\le S_0\le-|\Omega|+\int_*(n-a)d_0+\int_J(m-c)r_0 .
\end{equation}

If $\alpha=s$ or $\beta\le c$, the last term is nonpositive.
Since $n-a\le n/s$, we get $1\le(L-\beta)/s$, hence
$\beta\le z$. This is impossible for $z=0$, and strict when
$S_0>0$. We leave this alternative to the application.
For the rest of this section suppose $\alpha<s$ and $\beta>c$.
Then $\alpha>a$. Otherwise the term with $d_0$ is nonpositive, while $m-c\le m/L$ and
$(s-\alpha)/L<1$. Put
\[
 i=\alpha-a,\quad j=\beta-c,\quad H=a+z/2,\quad K=1-i-j,\quad
 C=ac+S_0,\qquad G=1-\alpha-\beta-C/(ij).
\]
We have $r_0=0$ above $\alpha$ and $d_0=0$ above $\beta$,
since the opposite limiting length there exceeds one.
On the two supports define
\[
 A_w=1-j-d_0(w),\quad B_v=1-i-r_0(v)
\]
with integrals $A,B$.

\begin{lemma}\label{lem:arms}
On the respective supports
\begin{equation}\label{eq:arm}
 i n(w)\le(n(w)-a)d_0(w),\qquad
 j m(v)\le(m(v)-c)r_0(v).
\end{equation}
Thus $n>a,\ m>c,\ d_0\ge\alpha,\ r_0\ge\beta$ there, and
$0\le A_w\le K-a,\ 0\le B_v\le K-c$. Also
\begin{align}
 iA+jB+\int_D (K-A_w-B_v)&\le ijG,\label{eq:expense}\\
 \max(iA,jB,iA+jB-AB/K)&\le ijG ,\label{eq:joint}
\end{align}
where $D=((0,\alpha)\times(0,\beta))\setminus\Omega$.
In particular $\alpha+\beta<1$.
\end{lemma}
\begin{proof}
Compare $(0+,w)$ with all incoming and no outgoing labels,
also allowed for $w\in X$. On the omitted length $n(w)$,
$r_0\le1-i$. Dropping the outgoing expense gives the first
bound by \eqref{eq:reset}. At $(v,0+)$ exchange the roles,
using $d_0\le1-j$ and outgoing domain of length $L=1+c$.
Use $n\le\alpha,m\le\beta$ to obtain the pointwise conclusions.

Substitute the two deficits in \eqref{eq:face-stop} and write
$|\Omega|=\alpha\beta-|D|$ to get \eqref{eq:expense}.
Here $K>0$ by the bounds on $A_w,B_v$. Rows of $D$ have length at most $j$ and columns at most $i$.
The integral is therefore at least $-jB$ and at least $-iA$.
It is also at least $-AB/K$ since
$K-A_w-B_v\ge-A_wB_v/K$. Thus $G\ge0$, as required.
\end{proof}

\subsection{Where a low rank can be followed by a one}
If $z>0$, then $A\le jG<j(s-\beta)$ gives a regular
$y\in(c,\beta)$ with $d_0(y)>z$. Thus $k(0+,y,X)=1$,
$r(y,X)=s$ and $d(y,X)=0$. In particular $k((0,c),X,X)=0$.
On $X^2$ the full incoming length is at most $L-y<1$ and
the outgoing length at most $z$, so $k(X,X,X)=1$.

For $v,y\in J$ consider the lengths of the sets of zero charges
\[
 P(v)=|\{u\in J:r(u,v)=0\}|,\qquad T(y)=|\{w<L:d(y,w)=0\}|.
\]
Both are nonincreasing. Write $R,Q_1$ for their respective
essential suprema above $\alpha,\beta$. We claim that
\begin{equation}\label{eq:first-trade}
 R\le\beta+A/j,\qquad Q_1\le\alpha+B/i,\qquad R+Q_1<1 .
\end{equation}
For $v>\alpha$ the limiting pair $(v,0+)$ has all outgoing
and no incoming labels. Omit $(0,\beta)$ and take the incoming
set of zero charge. The gain $jP(v)$ cannot exceed
$\int_0^\beta(1-d_0)=\beta j+A$. Exchange the roles at
$(0+,y)$ for $y>\beta$ to get the second bound.

For $x<c$ a one $k(u,v,x)$ forces $d(u,v)\ge L-x>1$,
so $r(u,v)=0$. Hence $r(v,x)\le P(v)$, with equality for
$v<\alpha$ since then $d(v,x)\le L-m(v)<1$.
Thus $r_0(v)=P(v)\ge R$ below $\alpha$. Likewise
$d_0(y)\ge T(y)\ge Q_1$ below $\beta$, since
$r(x,y)\le s-n(y)<1$ there. If $R+Q_1\ge1$ then
$K-A_w-B_v=r_0(v)+d_0(w)-1\ge0$ on the rectangle.
By \eqref{eq:expense},
$R+Q_1\le\alpha+\beta+A/j+B/i\le\alpha+\beta+G<1$,
a contradiction.

We now show
\begin{equation}\label{eq:last-center}
 k((0,c),(\beta,L),*)=0 .
\end{equation}
Consider pairs $x<c,\ \beta<y<s$ with $d(x,y)>0$.
Each outgoing $w$ exceeds $y$, since otherwise
$r(x,y)\ge s-x$ and $d(y,w)\ge L-w\ge z$.
If $d(x,y)<1-R$, the incoming omissions lie below $\alpha$,
where $r(v,x)=r_0(v)\le1-i$. Reset all such pairs as above,
adding mass on $(0,a)$ since $n(x)>a$ for $x<c$ gives
$k((0,a),J,(0,c))=0$. Hence almost every pair under
consideration has $d(x,y)\ge1-R$.

Consequently at least $\delta=1-R-Q_1>0$ of its outgoing
ranks $w$ have $d(y,w)>0$. Each has $r(y,w)\ge s-x>1-z$.
For $z=0$ this is impossible. Otherwise $w\notin X$ since
$d(X,X)=z$. Thus $k(y,w,\xi)=1$ on a positive part of $X$,
forcing $d(w,\xi)<z$ there. By strict response on $J\times X^2$
we have $r(w,\xi)>1-z$. So $d(x',w)>0$ for a positive
measure of $x'<c$. By Fubini, almost every center occurring
on a positive measure of our pairs must therefore have at least
$\delta$ of such centers above it. This is impossible within
$\delta/2$ of their essential supremum. This proves
\eqref{eq:last-center}, including $X$ by the first paragraph.

\subsection{The band and the outer sections}
For $z>0$ we have $d(y,X)=z$ above $\beta$ in $J$ by
\eqref{eq:last-center}, since $r(y,X)\le s-c=1-z$.
Below $\beta$, $d_0(y)>0$ gives $r(y,\xi)=s$ and
$d(y,\xi)=0$ for a positive part of $X$. All pairs $(y,\xi)$
have the same charges as $\xi$ varies in $X$, since $d(X,X)=z$.
Thus we may reset every such pair below $\beta$ to full incoming
and empty outgoing sections. The change integrates exactly since
consecutive marked pairs are impossible and $k(J,X,J)=0$ is fixed.
Add mass on $(0,a)$. On incoming omissions,
$r(v,y)\le s-n(y)<1$ stays fixed since $n(y)>a$ gives
$k((0,a),J,(0,\beta))=0$. Outgoing labels are all in $X$.
Apply Lemma~\ref{lem:reset} on $n(y)-a\ge1/m$ for every
integer $m>0$ to obtain $d(y,X)=0$ below $\beta$.

Write $I(x,y)=\1[r(x,y)=s]$ on $J^2$. Thus
\begin{equation}\label{eq:band}
 k(x,y,\xi)=1-I(x,y),\qquad k(y,X,X)=\1[y\ge\beta],\qquad
 k(X,X,X)=1\quad(\xi\in X).
\end{equation}
Indeed when $y<\beta$, $r(x,y)\le s-n(y)<1$.
For $y>\beta$, $r(x,y)>1-z$ requires a one $k(v,x,y)$
for some $v<c$. Then $x<\beta$ by \eqref{eq:last-center},
and $d(x,y)=0$ since $d(y,X)=z$ and the outgoing section
is final. Hence $r(x,y)=s$ since $r(v,x)<1$ throughout $J$.
For either value of $z$, $I(x,y)=k(0+,x,y)$ by alternation.
It is supported on $(0,\beta)\times(\beta,s)$ and has row
lengths $d_0(x)-z$ below $\beta$. Thus $\int I=\beta(s-\beta)-A$.

\begin{lemma}\label{lem:pin}
If $a(i-z)>zG$, in particular if $z=0$, then $c<\min(\alpha,\beta)$
and for $x<c$, $y,w\in J$ we have
\[
 k(x,y,w)=I(y,w),\qquad
 k(y,w,x)=O(y,w):=\1[d(y,w)-z(1-I(y,w))=s] .
\]
\end{lemma}
\begin{proof}
Every active column has length greater than $c$. Indeed on
$D$ response gives $r_0(v)+d_0(w)\le1$, so by \eqref{eq:arm}
$B_v\ge d_0(w)-i\ge ai/(n(w)-a)$. Integrate down the missing
part and use $B\le iG$ to get $n(w)-a\ge ai/(a+G)>z$.
Thus a one $k(x,y,w)$ with $x<c$ forces $w>\beta$ and
$y<\beta$. Now $r(y,w)>1-z$ forces $d(y,w)=0$ as above
(for $z=0$ directly by response), giving $I(y,w)=1$.
In particular $d(x,v)=d_0(v)$ for all regular $v$.

We already have $r(v,x)=r_0(v)$ for $v<\alpha$.
For $v>\alpha$ reset $(v,x)$ to the limiting full outgoing
and empty incoming sections. The outgoing omissions lie below
$\beta$ since $r(v,x)\le s-n(x)<1$ and $d(x,w)=0$ above
$\beta$. The incoming set misses $(0,c)$ by the column bound.
On the omissions $d(x,w)=d_0(w)\le1-j$, and the added ranks
in $(0,c)$ contribute zero by the same column bound. Thus
$r(v,x)=r_0(v)$ here too. Equality of nested sections proves
the second assertion, since a limiting one at the last rank
means precisely a full outgoing section in $J$.
\end{proof}

\section{The initial face of the enlarged problem}\label{sec:stop}
\subsection{Excluding a zero length}
Write $W(x)$ for \eqref{eq:relax} with $\eta=\widehat\kappa$
on the cube obtained by removing the initial length $a-x$
of $J$, keeping $N,z$ fixed. Put $v=(N-1)/2$, $y=z/2$,
$g=.035366$, $H_4(r)=((2r+1)^4-1)/8$ and
$G(r)=gH_4(r)-r^3/3$ as in Appendix~\ref{sec:first}.
Here $W(a)=0$. At $x=0$ the price equals the side $1+z$. Thus
\begin{equation}\label{eq:relax-edge}
 W(0)\le -G(v)+gH_4(y)-vy^2/4+7y^3/60 .
\end{equation}
Here we bounded the score by $(3+\widehat\kappa)(1+z)^4/8$
and used $\widehat\kappa\ge g$.

For $.69\le v\le1$ we have $G(v)>.02032$ by concavity
and the endpoints, so $W(0)<-.01$. For $v\ge1$ use
\eqref{eq:Gshape} with $\ell=0$ and complete the square in
$(1.46-v)_+$ to get
\begin{align*}
 W(0)&\le-.00203+gH_4(y)-.365y^2+7y^3/60+5y^4/24\\
 &\le-.00203+gy-.23y^2<-.00067 ,
\end{align*}
where $y\le.0925$. In particular $a>0$.

\subsection{The first variation}
We verify the assumptions of Appendix~\ref{sec:initial-face}.
In its notation, the incoming length at $(x,y)$ for $x\in J$
is $z+r(x,y)$. Hence the pair comparison at price $1+z$,
keeping the forced incoming length $z$, gives
\eqref{eq:free-pay}. Under a change of density on $J$ with
mass increment $e$, change $a$ to $a+e$. If $a<T$, keep $N$
fixed. If $a=T$, take $N+2e$ as the total length, preserving
this equality. Both signs are available even at an endpoint in
$N$, since at $a=T$ the ordinary score bound gives
$W_{\widehat\kappa}\le0$ without the restriction on $N$.
Transporting the rule by the quantile
map therefore gives stationarity in \eqref{eq:relax} for every
optimizer at these parameters. Consequently score differences
are stationary at fixed price.

There are no ties on free triples. Otherwise isolate a positive
measure set of ties of the same bit by requiring the first two
ranks to lie in disjoint rational intervals. Switching those bits
preserves the score. Under uniform addition of mass on $J$, the
derivative of the score difference is strictly signed. Indeed each
incident sum on a tie equals $1+z$, and at most $2z$ comes from $X$.
This contradicts stationarity. Thus \eqref{eq:band-test} holds,
with the full price on $X^3$.

Finally $W(a)=0\ge W(a-e)$ for small $e>0$. Thus the left
derivative of the score on these cubes is at least
$\Phi'_z(a)+3z^2/16-z^3\psi'(a)/40\ge\Phi'_z(a)+3z^2/16$. Count a rank at $0+$ in each position,
using the notation of Appendix~\ref{sec:initial-face}.
The middle table has area $L^2-|\Omega|$. In adjacent ones,
the two shared positions cost $\int_*(L-n)d_0$ and
$\int_J(L-m)(z+r_0)$. The last position costs at least
$z\int_J r_0$ by the forced incoming length on $J^2$.
Dropping the cost at the first position gives the upper bound
\[
 (1+z)(L^2-|\Omega|)+\int_*(n-a)d_0
      +\int_J(m-a)(z+r_0)-z\int_Jr_0 .
\]
Since $\Phi'_z(a)=(1+z)L^2-zas$, this gives
\eqref{eq:face-stop} with $S_0=3z^2/16$.

\paragraph{A face of positive area.}
We need $|\Omega|>0$. By \eqref{eq:face-stop} this follows
immediately for $z>0$. When $z=0$, consider also the faces of
the cubes defining $W(h)$, $0<h<a$. With $h$ in place of $a$
the same count gives
\[
 W'(h)\le -M+\int(n-h)d_0+\int(m-h)r_0 ,
\]
where $M$ is the area of that face's zero table. This holds almost
everywhere, with no optimality needed. The score is absolutely
continuous by slicing at the least label.

For a positive derivative both support lengths must exceed $h$.
Otherwise one integral is nonpositive and the other is at most $M$
by $n-h\le n/(1+h)$ and its analogue for $m$.
Thus $r_0,d_0\le1$ by alternation. Write $e,f$ for the lengths
where $n>h,m>h$, respectively. Then $W'(h)\le ef-h(e+f)$,
since only the intersection of those rows and columns can count
twice. Positivity requires $e,f>h$, hence $M>h^2$.
But $M\to|\Omega|$ as $h\uparrow a$ by monotone limits of the
sections. If $|\Omega|=0$ we could decrease $a$ slightly without
lowering $W$, contrary to its minimality.

\paragraph{A rectangular face.}
If $\beta<z$, then $d(v,0+)>1$ and $r_0(v)=0$ throughout $J$.
Thus $k(v,0+,w)=1$ precisely when $d_0(w)<1$, independently of $v$.
Equality gives zero since both charges increase with the center.
Hence $\Omega=J\times(0,\beta)$ up to null sets.

For $x<\beta<y<s$, $r(v,x)=0$ throughout $J$ by the rectangle
and alternation. The limiting pair $(0+,y)$ has all incoming and
no outgoing labels since $n(y)=0$. The outgoing set at $(x,y)$
misses $(0,\beta)$ by the rectangle. The reset of
Appendix~\ref{sec:initial-face} on this initial interval gives
the same two sections at $(x,y)$. Also for $x<\beta$, $\xi\in X$,
we have $r(x,\xi)=s$ since $r(v,x)=0$ and $d(x,\xi)\le z$.
Hence $k(x,\xi,*)=0$. These are exactly the decisions of
\eqref{eq:stripS} with $d=\beta$.

If $\beta\le a$, removing the strip can only increase the boundary correction, so
$W(a)-W(a-\beta)\le-\beta(\beta-3z/4)^2/3\le0$, contrary to
minimality of $a$. Otherwise, with $r=\beta-a$, subtract the
increment for the truncated strip of width $r$ from that for
the full strip. Since $a<.185$, both boundary corrections agree. We get
\[
 W(a)-W(0)\le r(r-3z/4)^2/3
       =\big[z^3-(z-r)(4r-z)^2\big]/48\le z^3/48<.00014 ,
\]
again impossible.

\paragraph{Two positive lengths.}
Thus $\alpha<s$ and $\beta>c$. We now have \eqref{eq:band},
with $I_0=\int I=\beta(s-\beta)-A$. Put $i=\alpha-a$,
$j=\beta-c$, $H=a+z/2$, $C=ac+S_0=H^2-z^2/16$.
Lemma~\ref{lem:arms} gives $C\le ij(1-2H-i-j)$.
Thus $27C\le(1-2H)^3$, or
\[
 (8H-1)(1+H)^2\le27z^2/16,\qquad
 H\le1/8+z^2/6<.131.
\]
Thus $a<T$, $\psi$ is locally one, and we may vary $N$ alone in \eqref{eq:relax}.
The derivative is
$-z^2/32+(N-1)^2/8-\widehat\kappa N^3/2$, strictly negative at
$3.94$ since $\widehat\kappa>.035366$. Hence $N<3.94$ and the
derivative is nonpositive, zero unless $N=2.38$. This gives
\begin{equation}\label{eq:cube}
 C\le ij(1-2H-i-j),\qquad
 \widehat\kappa N^3\ge(N-1)^2/4-z^2/16,\qquad
 96Q\ge8-N(N-3)^2-3Nz^2/4 .
\end{equation}

\subsection{The height when the band is empty}\label{sec:contact}
Suppose $z=0$, so $H=c=a$ and $Q=S_1(k)-s^3/3$ by
\eqref{eq:relax}. Then $a\le1/8$ by the preceding bound on $H$.
Apply Lemma~\ref{lem:pin}, whose hypothesis is automatic.
By stationarity in $a$, marking $(0,a)$ contributes $as^2$ to
the score at fixed price one. Indeed its mass changes at rate
$a$ under the direction $\1_{(0,a)}$, and $N,z$ stay fixed.

Apply the counting proof of Lemma~\ref{lem:delete} in these units.
There are no adjacent ones with a low end, since one incident
degree would be full and $s>1$. On $(0,a)^2$ both sections
have zero expense by fullness, and their lengths $1-i,1-j$
give payoff $1-ij$. Indeed for $x,y<a$ a one $k(v,x,y)$
is impossible below $\alpha$ in $v$ since $m(v)>a$ there.
Above $\alpha$ we have $r(v,x)=r_0(v)=0$ by the pin and
$d(x,y)=d_0(y)\le1-j$, so there is a one. Reverse the roles
for the other length. The retained unit cube has score at most
$(3+\kappa)/8$, so
\[
 \frac{3+\kappa}8
 \ge s^3/3+Q-as^2+a^2(1-ij)
 =1/3+Q-a^2(ij+2a/3) .
\]
Since $i+j<1-2a$, we have $ij+2a/3<1/4$. Thus $Q<5/108+1/256$
by Lemma~\ref{lem:preliminary}. This excludes $N\le3.90$ in
\eqref{eq:cube} since $8-N(N-3)^2\ge4.841$ on $[2.38,3.90]$.

Put $p=(i+j)/2$ and $K=1-2p$. By \eqref{eq:three} and
$\widehat\kappa\ge\kappa\ge\kappa_T$,
\begin{equation}\label{eq:onset-height}
 a^2(ij+2a/3)\ge Q-1/24-\kappa/8
 \ge 8\gamma_T-1/24-\kappa_T/8>.0020668 .
\end{equation}
The second inequality holds although $\kappa$ enters with a negative
sign. Indeed \eqref{eq:three} gives
$Q-8\gamma_T\ge N^4(\kappa-\kappa_T)/8$, hence
$Q-\kappa/8\ge8\gamma_T-\kappa_T/8+(N^4-1)(\kappa-\kappa_T)/8$,
and $N>1$. Use $u_T<.25463$ in the last step.
Since $a\le1/8$ we have
\[
 .0020668<a^2(ij+2a/3)\le
 \min\{a^2/4,\ (p^2+1/12)/64\}.
\]
Thus $a>.09$ and $.22<p<.41$, using $p<1/2-a$.

\subsection{The height when the band is present}\label{sec:arms-bound}
We first record the contribution from the band, valid also for
$z=0$.
Write $k_J$ for the restriction to $J^3$. For any trial there
preserving the ones forced by $I$, retain the prescribed band
table \eqref{eq:band}. Then
\begin{equation}\label{eq:outer}
 S_{1+z}(k)=S_{1-z}(k_J)+z(s^2+L^2)+cz(I_0+z\beta).
\end{equation}
Indeed, writing $M_J$ for the trial mass, adjoining the band adds
mass $z(s^2+L^2-I_0-z\beta)$. The additional adjacent mass at
the pair types $J^2,JX,X^2$ is respectively
\[
 2zM_J-zsI_0+z^2(s^2-I_0),\quad
 z^2[L(s-\beta)-I_0],\quad z^3(L-\beta).
\]
The remaining pair type contributes zero.
Substitution in \eqref{eq:relax} gives
\begin{equation}\label{eq:relax-exterior}
 \begin{split}
 W_{\widehat\kappa}&=S_{1-z}(k_J)+\mathcal E,\\
 \mathcal E&=-Q-s^3/3+zs^2/2+cz(I_0+z\beta)\\
 &\qquad-z^2\big[H^2+19H/16+(N+7)/32-z/12+z^2/8\big]+z^3/40.
 \end{split}
\end{equation}

Suppose now that $z>0$. Keep $N$ fixed. For $w=1-e$, $e\ge0$ small, replace $s,z$
by $s/w,(z-e)/w$ and transport the rule linearly on each interval.
This is feasible since $a<T$, even at $z=.185$. Multiply the resulting
inequality by $w^4$. The score on $J$ is unchanged since
$1-(z-e)/w=(1-z)/w$. Only the exterior remains to differentiate.
Putting $Z=z-e$, $D=s-w+Z/2$, its scaled value is
\[
 \begin{aligned}
 &-w^4Q-ws^3/3+wZs^2/2+cZ(I_0+Z\beta)\\
 &\quad
 -Z^2\big[D^2+19wD/16+(N+7)w^2/32-wZ/12+Z^2/8\big]+wZ^3/40.
 \end{aligned}
\]
The right derivative at zero is nonpositive. Completing the square
in $\beta$, with $X_0=s/2+z-\beta=(1-a)/2-j$, gives
\begin{equation}\label{eq:euler}
 0\ge4Q-\tfrac16+\tfrac{H^3}{12}-\tfrac H4+c(A+X_0^2)
      +\frac{z(N-3-2H+2H^2)}{16}
      +\frac{z^2(2N-5-z)}{32}-\frac{z^2(3+z)}{40}.
\end{equation}

Insert the bound on $Q$ from \eqref{eq:cube}. The lower bound
\[
 [8-N(N-3)^2]/24-1/6-.131/4+z(N-3-.262)/16+z^2(N-5-z)/32-z^2(3+z)/40
\]
is concave in each variable on $[2.38,3.90]\times[0,.185]$.
Its four corner values exceed $.002$. Thus $N>3.90$, and the
last two bounds in \eqref{eq:cube} are equalities.
Using $Q>Q_0$ in \eqref{eq:euler} now gives
\begin{equation}\label{eq:relax-height}
 H>.103803+H^3/3+z/6+4c(A+X_0^2)
   >.104+z/6+4cX_0^2 ,
\end{equation}
using $H>.1038$ from the first inequality. Indeed the
coefficient of $z$ is at least
\[
 (.9-.262+2\cdot.131^2)/4+z(2.8-z)/8-z(3+z)/10>1/6
\]
by concavity and the endpoints $0,.185$.

\paragraph{Width and persistence.}
Put $\nu=C/(ij)$. Applying the arithmetic-geometric mean inequality
to $i,j/2,\nu$ and using $i+j+\nu\le1-2H$ gives
\[
 X_0\ge X_*=(1-a)/2-2(1-2H)+6(C/2)^{1/3}.
\]
Suppose $z\ge.072$, so $c>.152$. At fixed
$t=H-.104-z/6\in(0,.015)$, both $C$ and $X_*$ increase with $z$.
Indeed $C=(.104+t+z/6)^2-z^2/16$. At $z=.072$ this gives
\[
 X_*\ge-1.076+3.5t+6[(.013132+.232t+t^2)/2]^{1/3}>.044+10t .
\]
The middle expression is concave in $t$, since the root is the
geometric mean of $H-z/4,H+z/4,1/2$. Check the two endpoints by cubing.
But \eqref{eq:relax-height} gives
$t>.608(.044+10t)^2\ge .608\cdot1.76t>t$.
Therefore $z<.072$. Using $27C\le(1-2H)^3$ once more,
\begin{equation}\label{eq:stop-height}
 .104+z/6<H<.127,\qquad a>.08 .
\end{equation}
Finally $a(i-z)>zG$ in the notation of Lemma~\ref{lem:pin},
or equivalently $ci+z\nu>z(1-\beta)$. Indeed it suffices that
$4cC>zj(1-\beta)^2$. We have
$27j(1-\beta)^2\le4(1-c)^3$ and
\[
 27cC>27(.104+2z/3)(.0108+.03z)>.72z>z(1-c)^3 .
\]
The first inequality uses \eqref{eq:stop-height} and the last uses
$(1-c)^3<.896^3<.72$. The middle difference equals
$.0303264-.44136z+.54z^2$, which decreases on $[0,.072]$ and
exceeds $.0013$ at $.072$. Thus Lemma~\ref{lem:pin} applies throughout
$(0,c)$, and $i>z$.

\paragraph{Consequences in both cases.}
We have proved $3.90<N<3.94$, $z<.072$ and $.08<a\le H<.127$.
In particular the last two inequalities in \eqref{eq:cube}
are equalities. Thus
\[
 \kappa\le\widehat\kappa\le\frac{(N-1)^2}{4N^3}<.03545
\]
since the ratio decreases for $N>3$.

\section{Copying the initial interval}\label{sec:parent}
We return to the maximizer of \eqref{eq:relax}.
The interval $J$ has length $s=1+a$ and the price on it
is $\lambda=s-c=1-z$. From now on $t,q$ denote new cuts
inside this interval. Write $n_k,d_k$ for the incoming and
outgoing degrees there.

\subsection{The initial interval}
Now $k$ denotes just the restriction to $J^3$. Thus
$n_k=r,\ d_k=d-z(1-I)$ in the notation of \eqref{eq:band}.
By Lemma~\ref{lem:pin}, for $0<w<c$ we have
\[
 k(w,x,y)=I(x,y)=\mathbf1_{\{n_k(x,y)=s\}},\qquad
 k(x,y,w)=O(x,y)=\mathbf1_{\{d_k(x,y)=s\}} .
\]
Each degree that is not full is at most $\lambda=s-c$.
On $I$ we have $d_k=0$ by \eqref{eq:band-test}, and similarly
on $O$ we have $n_k=0$.

Put $q=\beta$, $t=\alpha$, so $c<\min(t,q)$.
The row lengths of $I$ below $q$ equal $d_0-z\ge t-z>0$.
The column lengths of $O$ below $t$ equal $r_0\ge q$.
Both vanish elsewhere, with supports contained in
$(0,q)\times(q,s)$ and $(t,s)\times(0,t)$ respectively.
Indeed $O(y,x)=0$ for $y<t$ since $m(y)>c$
in $\Omega$ forces $k(y,J,(0,c))=0$ by alternation.
Consequently
\begin{equation}\label{eq:child-response}
 k(x,y,w)=1\quad\Longleftrightarrow\quad
 n_k(x,y)+d_k(y,w)\le\lambda .
\end{equation}
Indeed off $I(y,w)$ this is precisely \eqref{eq:band-test}
with no equality. On $I(y,w)$ the bit is one, $d_k(y,w)=0$,
and $n_k(x,y)<s$ since $y<q$.

\subsection{Cuts, areas and permitted comparisons}
Put $U=U_k$, $V=U_{\bar k}$, taking all traces on $(0,s)$.
Then $\inf_{x>0}U(x)=q$. For $w<c$, the pin gives $U(w)=q$
a.e.\ since the support of the row lengths of $I$ is $(0,q)$,
and $U$ is nondecreasing. Similarly $V=t$ on $(0,c)$.
For $x<q$ we have $d_k(v,x)>0$, whence $n_k(v,x)\le\lambda$.
Thus a zero outgoing degree at $(x,y)$ forces $n_k(x,y)=s$
by \eqref{eq:child-response}. The converse was proved above. In particular
\[
 I(x,y)=\mathbf1_{\{x<q,\ y>U(x)\}},\qquad
 O(x,y)=\mathbf1_{\{y<t,\ x>V(y)\}} .
\]
Write $R=U-q$ below $q$, $S=V-t$ below $t$, and $A=\int R$,
$B=\int S$. The two full areas and the normalized parameters are
\[
\begin{gathered}
 I_0=q(s-q)-A,\qquad O_0=t(s-t)-B,\\
 j=q-c,\quad i=t-a,\quad F=t-c=i-z,\\
 K=s+c-q-t=1-i-j,\qquad D=q-t=j+z-i .
\end{gathered}
\]
Reflection preserves the deficits $A,B$ of Lemma~\ref{lem:arms} in these units.
The two arm inequalities bound the corresponding full lengths
below by $t-z$ and $q$, respectively. Thus
$R\le K-a$ and $S\le K-c$ before any choice of order.

\subsection{The band and the reflected score}
The only trials we need on the child cube preserve all the ones
required by the exterior. Keep the table $I$ and the cut $q$ in \eqref{eq:band}. For mass changes pull
both tables back along the sampling map. Call a trial \emph{guarded}
if it keeps every one forced by $I(y,w)$ or $O(x,y)$ in
$(x,y,w)$. The second condition lets us work in either order.

By \eqref{eq:relax-exterior} the child maximizes its own score
among guarded trials with fixed exterior. The pair modifications
of Lemma~\ref{lem:pair} that we use below are guarded, so that
lemma applies to the child at price $1-z$. Even if a trial creates
additional full sections, the exterior still uses the prescribed
table. In \eqref{eq:relax-exterior} we use $\beta=q$ and
$I_0=q(s-q)-A$, referring always to the original order of the cuts.

For $z>0$ we have $4X_0=2K-2D-2H+3z$. Thus
\eqref{eq:relax-height} gives
\begin{equation}\label{eq:height}
 H>.103803+H^3/3+z/6+c(K-D-H+3z/2)^2 .
\end{equation}
For either value of $z$, Lemma~\ref{lem:arms} gives
\begin{equation}\label{eq:areas}
 \max\{iA,jB,iA+jB-AB/K\}\le ij(K-2H)-H^2+z^2/16 .
\end{equation}
In particular $2H<K<1$. Both rises are less than $.95K$,
since $c\ge a>.08$.

\subsection{The cost of copying the initial interval}
Keep the guards when $z>0$. At $z=0$ no guards are needed.
Write $q_o,t_o$ for the cuts
before reversal and keep $D=q_o-t_o$ throughout. Reverse the child if necessary to have
$t\le q$, interchanging $q,t$, $I,O^{\mathsf T}$, $U,V$, $R,S$
and $A,B$ accordingly. Let $\epsilon=1$ in the original order
and $0$ in reverse, so now $q-t=|D|$. Write
\[
 \begin{gathered}
 L=(0,t),\quad F=t-c,\quad J=q-c,\quad
 A_0=\int_L R,\quad A_X=A-A_0,\\
 \Gamma=\int_{x<t,\,y<q}(S(x)+R(y)-K)_+\,dx\,dy .
 \end{gathered}
\]
In this order $F,J$ are $i-z,j$ or $j,i-z$.
In particular $F,J>0$.

The new rule $k'$ keeps $k$ on $(t,s)^3$. On triples
with a low rank (a rank below $t$) use the following decisions,
where $\widehat U=q$ below $t$ and $\widehat U=U$ on $(t,q)$.
\begin{equation}\label{eq:copy-rule}
\begin{array}{ll}
 x<t:& k'(x,y,w)=\1[y<q,\,w>\widehat U(y)],\\
 w<t:& k'(x,y,w)=\1[y<t,\,x>t],\\
 x,w>t,\ y<t:& k'(x,y,w)=1 .
\end{array}
\end{equation}
The rule is obtained by mapping $L$
linearly onto $(0,c)$ and fixing the other ranks. Indeed the outer decisions follow from the pins,
and the low center between two higher ranks gives a one by
\eqref{eq:child-response}. Indeed at the mapped center $p<c$ the incoming
degree $n_k(x,p)=\int O(v,x)\,dv$ vanishes for $x>t$, as $O$ is supported in
$(t,s)\times(0,t)$, and the outgoing degree $d_k(p,w)=\int I(w,v)\,dv$ is at
most $s-q<\lambda$. Pull back the exterior tables as well.
The two prescribed tables in
the chosen order gain areas $A_0,B$, respectively. Indeed only
rows below $t$ of the first and columns below $t$ of the second
are affected. Thus the original exterior term increases by
$zcE$, with $E=\epsilon A_0+(1-\epsilon)B$.

The loss $\ell$ compares $k$ with the rule on the full cube that
equals $k'$ on the child cube, reversed back when $\epsilon=0$, and
that keeps the pulled back band table, the cut $q_o$ and the
prescribed decisions. This rule is a trial for \eqref{eq:relax}
with the same $N$, $z$ and $a$. It keeps every one forced by its
tables, so \eqref{eq:relax-exterior} applies to it, and $\ell\ge0$
by the definition of $\widehat\kappa$.

\begin{lemma}[Cost of the substitution]\label{lem:copy}
Write $\Gamma_0$ for the part of $\Gamma$ over $L^2$.
The loss $\ell$ in the objective $W_{\widehat\kappa}$ satisfies
\[
 0\le\ell\le A_0B+(t-c)\Gamma-c\Gamma_0,\qquad K\Gamma\le AB .
\]
\end{lemma}
\begin{proof}
Write $G(p)$ for the sum of child score integrals with a rank
$p$ marked once, summed over all positions. For $p<c$ it is constant, say $G$.
Give the ranks density
$1+\eta[(t/c)\1_{(0,c)}-\1_L]$.
The exterior change is exactly $\eta zcE$ since only one
coordinate of the table can be low. Here \eqref{eq:outer} depends
on the band only through $I_0$ and $\beta$, the density change
has zero total mass on $(0,t)$ and vanishes above $t\le\beta$, and
$I_0$ is linear in the table. Stationarity in this
two-sided change gives
\[
 \int_L G(p)\,dp=tG+zcE .
\]
Put $u(x)=n_k(x,0+)$, $v(y)=d_k(0+,y)$.
These are $s-t-S(x)$ below $t$ and $s-q-R(y)$ below $q$,
respectively, and zero otherwise. An initial mark at either end of
adjacent ones is impossible, by fullness and the vanishing
opposite degree. For a central mark use \eqref{eq:child-response}. Thus
\begin{align*}
 G&=\lambda(I_0+O_0)+\iint(\lambda-u(x)-v(y))_+\,dx\,dy\\
  &=\lambda(s^2-qt)+F I_0+J O_0+\Gamma ,
\end{align*}
where $I_0,O_0$ now refer to the chosen order. For $k'$ the
corresponding value throughout $L$ is
\[
 G'=\lambda(s^2-qt)+F[q(s-q)-A_X]+Jt(s-t)
    =G+F A_0+JB-\Gamma .
\]
Indeed a low center gives one precisely when the first label
exceeds $t$ or the last exceeds $q$. The two incident lengths are
now $(s-t)\1[x<t]$ and $(s-\widehat U(y))\1[y<q]$,
with the second expression taken as zero above $q$.
Thus the central integrand is again the positive part, since
$\widehat U-q<K$, and the overlap term vanishes.

For $x,y\in L$ offer incoming $(V(x),s)$ and outgoing $(U(y),s)$.
The trial respects any guards and both expenses vanish by fullness.
By Lemma~\ref{lem:pair}, with $p_0=\lambda^2-FJ$,
\[
 \pay_\lambda(x,y)\ge
 \lambda(u(x)+v(y))-u(x)v(y)
 =p_0-JS(x)-FR(y)-S(x)R(y).
\]
Write $D(x,y)$ for the excess over this trial. For $k'$ the
payoff on $L^2$ is exactly $p_0$.

There are two gains we can retain. When $y<c$ keep the incoming
section fixed and add all profitable outgoing $w<q$. The pin
gives $d_k(y,w)=v(w)$, so the marginal payoff is
$\lambda-u(x)-v(w)=S(x)+R(w)-K$. When $x<c$ keep the outgoing
section fixed instead and add profitable incoming $w<t$,
earning $S(w)+R(y)-K$ per added label. Both gains vanish on
$(0,c)^2$ by the caps, since the rises there are zero. Thus
\[
 \int_{L^2}D\ge c\Gamma+c\Gamma_0 .
\]

Apply the counting proof of Lemma~\ref{lem:delete} on $L$,
using the actual marked integral in each rule. For $k$ a one
with outer labels below $t$ and center above $t$ is impossible
since $2t<s+c$. Adjacent ones with only their two ends
in $L$ are impossible by the peak argument of Lemma~\ref{lem:delete}.
For $k'$ both exclusions follow directly from the low decisions.
The retained cubes coincide, so
\[
 -\ell=t(G'-G)+\int_{L^2}(\pay_\lambda-p_0)
       = -A_0B-t\Gamma+\int_{L^2}D .
\]
Finally $K(S+R-K)_+\le SR$ by the caps.
\end{proof}

\subsection{The lower bound from the parent}
Write $S'=S_\lambda(k';(c,s))$.
Deleting just $(0,c)$ gives the exact identity
\begin{equation}\label{eq:retained}
 S'=-\mathcal E'-\ell-cG'+c^2p_0 ,
\end{equation}
where $\mathcal E'$ in \eqref{eq:relax-exterior} uses $q_o$ and
$I_0'=q_o(s-q_o)-\epsilon A_X$. Thus all the dependence on
the old rises outside $X=(t,q)$ is in the single loss $\ell$.

Put $\rho^3+3\rho=1$ with $\rho>0$, $m_0=K(1-K)/2$, and set
\begin{align*}
 \mathcal B_0(w,K)&=3w^4/8+K((w-K)^3-K^3)/24,\\
 J_\rho&=(1-K^2)(K-\rho)^2(3-2\rho K-K^2)/48,\\
 P_0&=J_\rho+(H-m_0)^2[(1-K)^2/4+(H+2m_0)/3]
                   +(1-K^4)(Q-8\gamma_T)\\
 &\quad+\tfrac1{32}\big[z^2(N-3-.8z-2H+2K^2+4zK/3)\\
 &\hspace{35mm} +(8H(K-H)+4Kz+2z^2)(z-D)^2\big].
\end{align*}
Expansion of \eqref{eq:retained} gives
\begin{equation}\label{eq:lower-child}
\begin{split}
 S'+\ell={}&\mathcal B_0(1-z,K)+QK^4+P_0\\
 &+c(F+\epsilon z) A_X .
\end{split}
\end{equation}
The expansion is a polynomial identity in $a,z,N,Q,q_o,t_o$
modulo $\rho^3+3\rho=1$ and is most easily confirmed by computer
algebra. For a way to check it by hand, first collect the two area
terms $zc\epsilon A_X$ and $cF A_X$. In the constant part
the cut dependence at fixed sum $T_0=q+t=1+2H-K$ collects into
$-c(K-a)(qt+zq_o)$. In particular the directed square comes from
\[
 4(qt+zq_o)=(T_0+z)^2-(D-z)^2 ,
\]
regardless of which of the two cuts is larger. After removing the square in $D-z$
and the other explicit $z$ terms, the derivative of the remainder
in $H$ is $(H-m_0)(H+(1-K)/2)$. The factorization in $K$ uses
$48\cdot8\gamma_T=2+3\rho^2$ and $\rho^3=1-3\rho$.
All the displayed terms of $P_0$ are nonnegative.

\section{The common comparison}\label{sec:residual}
We shall prove that both the original and the new gaps vanish. The substitution of
Appendix~\ref{sec:parent} has separated
the two tasks. We can count the score of $k'$ exactly outside
$(t,s)^3$. On this cube the rule is still $k$, so we can use
its response inequalities and all its guarded variations.

\subsection{The same face at a second scale}
Keep $K,D,H,N,z,Q,\kappa$ from Appendix~\ref{sec:parent}, with
$D$ still signed. Measure all child lengths in units of $K$,
areas in units of $K^2$ and scores in units of $K^4$.
Put $p=(1-K)/2$ for both cases. Use the notation of Appendix~\ref{sec:faces}, with
\[
 P=1/K,\quad d=|D|P,\quad\delta=zP,\quad r=(H+z/2)P,\quad
 T=(P-1-d-\delta)/2,\quad J=T+d .
\]
Thus $r$ denotes the length of the initial interval in the new
units. The child has cuts $t=T+r$, $q=t+d$, length
$s=q+1+T$ and price $b=s-r=P-\delta$. Both rises vanish
on $(0,r)$, and their respective bounds are
$1-h+\delta/2$, $1-h-\delta/2$ in some order, where $h=HP$.
These come from $K-a,K-c$ in the original order. Both bounds are below $.95$.
Scale $\Gamma,\Gamma_0$ by $K^{-3}$. Write $A_0,A_X,A,B$ for the rescaled areas and $\ell$ for
the rescaled loss. Put
\[
 \begin{gathered}
 u=(P-1)/2=pP,\quad I_1=T+\epsilon\delta,\quad
 J_1=J+(1-\epsilon)\delta,\quad Y=I_1J_1=u^2-\bigl(d+(1-2\epsilon)\delta\bigr)^2/4,\\
 W=Y(1-2h)-Ph^2+P\delta^2/16,\qquad
 \chi=\frac{1-2h}{(1-h)^2-\delta^2/4}\le1 .
 \end{gathered}
\]
By Lemma~\ref{lem:copy} and \eqref{eq:areas},
\begin{equation}\label{eq:copy-error}
 \begin{gathered}
 \ell\le X_0AB,\quad X_0=1+(T-r)_+,\qquad
 \max\{I_1A,J_1B,I_1A+J_1B-AB\}\le W .
 \end{gathered}
\end{equation}
Indeed $(R+S-1)_+/(RS)$ increases in each positive argument
up to its cap, so $\Gamma_0\le\chi A_0B$ and
$\Gamma-\Gamma_0\le\chi A_XB$. As $r<1$ by $K>2H=a+c$,
\[
 \ell\le A_0B+(T-r)\Gamma_0+T(\Gamma-\Gamma_0)
      \le [1+\chi(T-r)_+]AB .
\]
The area coefficients
are $iP,jP$ in the original order and $jP,iP$ after reversal.
Keeping their product intact will let us use a single quadratic
estimate for the two orders.

Put $\mathcal B(w)=\mathcal B_0(w,1)$, $R_*=T^2/2+rT$ and
\[
 Z=S_b(k';(r,s))-\mathcal B(b)-Q+A_XT^2/2 .
\]
Since $N>3.9$ and $.8z<.058$, \eqref{eq:lower-child} gives
\begin{align}
 Z+\ell&\ge f(P)+g+f_2+(P^4-1)(Q-8\gamma_T)+A_XR_* ,\label{eq:child-floor}\\
 f(P)&=(P^2-1)(1-\rho P)^2(3-2\rho/P-1/P^2)/48,\notag\\
 f_2&=P^4(H-pK)^2[p^2+(H+2pK)/3],\notag\\
 32g&=\delta^2[(.842-2H)P^2+2+4\delta/3]
       +[8HP(1-HP)+4\delta+2\delta^2](\delta-d)^2 .\notag
\end{align}
Here $J_\rho P^4=f(P)$, and $(z-D)^2P^2\ge(\delta-d)^2$
also when the order was reversed.

The low decisions \eqref{eq:face-low} hold for $k'$ with the
original threshold $U$ on $X=(t,q)$ and constant threshold $q$
below $t$. Indeed the first and last sections are the pullbacks
of $I,O$. On the unchanged cube, pairs $(x,y)$ with $x\in X$,
$y>U(x)$ have full incoming and zero outgoing degree.
Use \eqref{eq:low-count} with area $A_X$. Writing $w=1+d+2v$ and
$\Phi_v=(1+d)(1+d+v)^3/3-dv^3/3-(d-A_X)v^2/2$, we have
\begin{equation}\label{eq:cost}
 \mathcal L(w,v)+(1+d)^4/24+\Phi_v
 =\mathcal B(w)+1/24-d^3/24-vd^2/4-A_Xv^2/2 .
\end{equation}
At the starting face $q+1$ the price $1+d$ equals the remaining
length. Hence $S(q+1)\le(3+\kappa)(1+d)^4/8$.
We have $\kappa<.03545$ by Appendix~\ref{sec:stop}.
Use \eqref{eq:cost} at $v=T$, $Q\ge Q_0$ and the definition of
$\Delta$ to obtain
\begin{equation}\label{eq:child-ceiling}
 Z\le B_0(d)-Td^2/4+\int_0^T\Delta,\qquad
 B_0(d)=\frac{1-d^3}{24}+\frac{.03545(1+d)^4}{8}-Q_0 .
\end{equation}

\begin{lemma}[Two scalar comparisons]\label{lem:scalar}
Use the preceding definitions and \eqref{eq:copy-error} with
$H\le.127$, $2H<K<1$, $i>z$ and $j>0$. Assume either
\begin{itemize}
\item a positive gap $0<z\le.072$, $.104+z/6\le H$
and \eqref{eq:height}, or
\item an empty band $z=0$, $H=a$, $.22<p<.41$ and \eqref{eq:onset-height}.
\end{itemize}
Then $1.56<P<3.45$, $d<1$ and $R_*>C(d)$.
Put $M=f(P)+g+f_2-B_0(d)-E(d)$, using $C,E,L$
from Appendix~\ref{sec:faces}. Either for some $v\ge.185$
\begin{equation}\label{eq:wide}
 M+L(v)>X_0AB,
\end{equation}
where $L(v)>0$ requires $R_*>C(d)+(d-v)_+^2/(2d)$ for $d>0$,
or $P\ge2.4$, $d<.185$ and for
$\lambda=(3/16-d/2)/24$,
\begin{equation}\label{eq:narrow}
 \begin{split}
 M+L(.28)+\lambda[R_*-U_*(d)-(T-.2)_+\lambda/4]\\
 >\max\{(T+.8+d)B^2/4,X_0AB+\chi\lambda(q+J)B\}.
 \end{split}
\end{equation}
In the latter case, with $y=(3.1-P)_+$, we also have
$f\ge.0245 y^2$ and $g\ge.036 d^2$.
\end{lemma}
The proof in Appendix~\ref{sec:parent-check} uses only elementary
inequalities. It gives \eqref{eq:wide} when $P\le2.4$ or $d\ge.185$,
and \eqref{eq:narrow} when $P\ge2.4$ and $d<.185$. The extra condition in \eqref{eq:wide} pays for the
area term in \eqref{eq:saving} precisely when we use that saving.

In the face formulas $h$ again denotes height above $q+1$.
We apply the moving face to $k$, using $A_X$ for its area and
$J_h=(q,w)$ for its right interval to distinguish it from the
number $J=T+d$. The cap and $I$ give
\eqref{eq:face-weak}, and \eqref{eq:child-response} gives response. Consequently
\eqref{eq:ordinary} with \eqref{eq:saving}, inserted between
\eqref{eq:child-floor} and \eqref{eq:child-ceiling}, rules out
\eqref{eq:wide}. We have reached \eqref{eq:narrow}.

\subsection{If the first trace rises}
Suppose $A>0$, and put $u_*=\mathop{\rm ess\,sup}_{x<q} R(x)$.
Take regular $x<q$ with $u=R(x)>0$.
Use the marked-label test with $D_x=(q,q+u)$. On this interval
$Y_y>0$ by the trace, and $\theta_y\ge r$ by the initial section.
All changes are guarded. Indeed an erased triple $(i,v,x)$
has $i<t$, $x<q$, excluding both $O(i,v)$ and $I(v,x)$.
An erased $(x,y,z')$ has $y>q$, so neither $O(x,y)$ nor
$I(y,z')$ holds. For the first erasure, fullness gives $n(i,v)\ge s-t-S(i)$ and $o(v,x)\ge s-q-u$.
Thus the cost per erased bit in that erasure is at most
$S(i)+u-1$, and in \eqref{eq:triangle} we may use
\[
 C_x=\int_0^t(S(i)+u-1)_+\,di\le \chi uB.
\]
Here we used the same two caps as in \eqref{eq:copy-error}.
We apply Lemma~\ref{lem:charge} with $\mu=1/24$.
Since $k_1(z')$ counts all failed labels in $D_x$,
$k_1(z')\ge u l(z',h)$. When $m<h$ this gives
\[
 H(m,k_1)\le -(h-m)u l .
\]
Hence \eqref{eq:shortfall} holds with
$e=(\mu-u)_+(h-m)_+l$.
Write $M_0$ for the left side of \eqref{eq:narrow}.
Combining \eqref{eq:integral} with \eqref{eq:child-floor} and
\eqref{eq:child-ceiling}, using $R_*>C(d)$, gives
\[
 M_0\le \ell+\lambda(q+J)C_x/u+\iint e .
\]
Thus $u\ge\mu$ is impossible by \eqref{eq:copy-error} and
\eqref{eq:narrow}. We have $u_*\le\mu$.

Now the caps give $\Gamma=C_x=0$, so $\ell\le A_0 B$.
Also $Y_y\ge T$ for almost every $y\in D_x$
by the first marked test. Thus no failure has $z'\in D_x$.
Indeed $k(x,z',w)=1$ there for $w>q+1=s-T$, and $y>x$.
We claim that
\[
 u\iint(h-m)_+ l(z',h)\,dz'\,dh\le\ell .
\]
To see this, start with the trial $k'$ and fill all the failed
triples $(y,z',w)$ with $m(z')<h$.
They are unchanged by the substitution, since $y,z',w>t$.
Two such additions cannot occur in consecutive windows,
since $y\in D_x$ and $z'>q+u$. The incoming degree at $(y,z')$
in $k'$ is at most $s-t$ by the new low decisions.
The outgoing degree at $(z',w)$ is at most $m(z')+T-h$,
since low last labels give zero there. Therefore each addition
earns at least $h-m(z')$, preserving the exterior tables.
Optimality before the substitution proves the claim. Thus
\[
 u M_0\le u(\ell+\iint e)\le\mu A_0 B ,
 \qquad u_* M_0\le \mu A_0 B .
\]
In particular $A_0 B>0$.

For $x<t$ we can improve the marked test and average it over
the lower interval. The table $O$ gives $\theta_y\le V(x)=t+S(x)$.
In the second marked test use
\[
 (\theta_y-r)Y_y-T\theta_y\le TY_y-Tt+S(x)(Y_y-T)\le TY_y-Tt+S(x).
\]
Thus $\mathcal C_y$ averages at most the right side, and we may
replace $v=(1+d)^2/4$ by $S(x)$ in \eqref{eq:triangle} and
\eqref{eq:integral}. Integrate
$u[M_0+\lambda(v-S(x))]\le\mu A_0B$ over $r<x<t$. This gives
\[
 M_0+\lambda v\le\mu TB+\lambda u_*B/A_0
         \le\mu TB+\lambda\mu B^2/M_0 .
\]
But $M_0>(T+.8+d)B^2/4$ by \eqref{eq:narrow}.
Using $M_0(\mu TB-M_0)\le(\mu TB)^2/4$ we conclude
\[
 (3/16-d/2)[6(1+d)^2(T+.8+d)-4]<T^2 .
\]
Subtract $T^2$ from the left. By concavity in $T$, test
$0$ and $1.225-d/2$. Both resulting quartics have negative
coefficients of degrees two through four, so it suffices to
test $d=0,.185$. All four values exceed $.027$.
This contradiction proves $A=0$.

\subsection{If the first trace is constant}
We have $A=0$, so $A_X=0$ and $\ell=0$ even if $B>0$.
On $I=(t,s)$ the unchanged cube has
$k(I,X,(q,s))=1$ and $k(X,(q,s),I)=0$ by the full sections.
These are the only two decisions on the cube we need.

Reflect and complement this cube. It is an admissible trial in
\eqref{eq:relax} with the same $N$, new gap $d$ and new
$a$ equal to $T$. Indeed $d<.185$, and $|I|=1+d+T$.
The new lower cut is $(N-1-d)/2=T+l$ with $l=(N-b)/2>0$.
As $T>.5$ the correction vanishes. By \eqref{eq:cost}, its value of $W_{\widehat\kappa}$ is precisely
$Z-ld^2/16$. Thus
\[
 f+g+f_2+(P^4-1)(Q-8\gamma_T)\le Z\le ld^2/16 .
\]
But $2l=N-P+\delta<1.09+y$ since $\delta<.25$.
By Lemma~\ref{lem:scalar} we have $f\ge.0245y^2$ and
$g\ge.036d^2$. Since $.7d^2<.0245$ for $d<.185$,
\[
 f+g\ge(.7y^2+.036)d^2,\qquad
 .7y^2+.036>(1.09+y)/32 .
\]
Hence $d=0$ and every term on the left vanishes.
In particular $z=0$, $Q=8\gamma_T$, $K=\rho$ and $H=pK$.
Now \eqref{eq:areas} gives $B=0$ as well.

\section{Verifying the two scalar comparisons}\label{sec:checks}\label{sec:parent-check}
We prove Lemma~\ref{lem:scalar}. A larger initial interval reduces
the area available to the rises. The useful quantity is the
square root of their product. Its natural upper bound vanishes
at exactly the height where the term $f_2$ in the score vanishes,
up to the correction for $\delta$.

\subsection{Two lower bounds on the height}
Recall $u=(P-1)/2=pP$ and observe that
$Y\le(T+\delta)J=u^2-(d-\delta)^2/4$.
For $z=0$ $H>.161-.1635p$, or $h>.07925P+.08175$.
Indeed with $v=p-.33$ and $b=.161-.1635p$ one has
\[
 .0020668-b^2(p^2+2b/3)>
 10^{-6}-.000004|v|+v^2(.003-.021|v|-.027v^2)>0
\]
by expansion and $|v|\le.11$. Apply \eqref{eq:onset-height}.
For $z>0$ recall $H>.104+z/6$.

The following three factors will control both cuts. Put
$e=H-.02z$, $I=(T+\delta)/P$, $J'=(T+d)/P$.
Then $I+J'=2p$, $IJ'\ge Y/P^2$ and $e^2\le H^2-z^2/16$
since $.04(.104+z/6)>(1/16+.02^2)z$ for $z\le.072$.
Thus $0\le W$ gives
\begin{equation}\label{eq:three-factors}
 e^2\le IJ'(1-I-J'-2e),\quad e\le pK,\quad
 e\le (\sqrt x-x)/2\quad(x=I,J').
\end{equation}
Indeed, apply the arithmetic-geometric mean inequality to the
first two factors or the two other than $x$. This gives
$e^2\le p^2(K-2e)$ or $2e\le\sqrt x(1-x-2e)$.

In particular $P<3.45$. Otherwise $Pe>.07925P+.08175$ in both
cases, whereas this line exceeds $p$ at $3.45$ and has larger
slope thereafter. Hence $\delta<.25$.

Suppose $d\ge1$. Then $J'\ge(1-z)/2$.
When $z=0$, $ij=Y/P^2\le1/4-1/(2P)<.106$,
so \eqref{eq:onset-height} forces $H>.104$. Thus in either case
$e\ge.104+.146z$, impossible by the tangent at $1/2$ in
\eqref{eq:three-factors}, giving $e<.10356+.074z$.
This proves $d<1$.

For $z>0$, \eqref{eq:height} gives a family of affine bounds.
Decrease $c$ to $H$ and replace $D$ by $d/P=|D|$ in the square.
For $D\ge0$ nothing changes. For $D<0$ the square can only decrease,
since $(x+|D|)^2\ge(x-|D|)^2$ for $x=K-H+1.5z>0$.
Then decrease $H$ to $.104$ on the right, using
$(H^3/3+H(w-H)^2)'=(w-2H)^2$ at fixed $w$.
Apply $.104x^2\ge sx-s^2/.416$. Thus for $s\ge0$,
\begin{equation}\label{eq:ht-tan}
 h\ge(.103803+.104^3/3-.104s-s^2/.416)P
       +s(1-d)+(1/6+1.5s)\delta .
\end{equation}
We will use in particular $s=.031$ and $.022$, which give
\[
 h\ge .0985P+.031(1-d)+.21\delta,\qquad
 h\ge .1007P+.022(1-d)+.199\delta .
\]
When $P\le2.4$, the second bound and $h\ge .104P+\delta/6$
also follow for $z=0$ from $h>.07925P+.08175$.

\paragraph{A common height for the two cuts.}
Take tangents in \eqref{eq:three-factors}, at $P=1.8$ for
$p=(1-1/P)/2$ and $I=16/121$ for the square root. Thus
\[
 Pe\le p\le(25P-9)/162,\qquad e\le 1/11+3I/16 .
\]
For $z>0$ or $P\le2.4$, take $s=.08,.022$ in \eqref{eq:ht-tan}
and round down to the common bounds
\[
 h\ge.0799P+.08(1-d)+.28\delta,\qquad
 h\ge.1007P+.022(1-d)+.199\delta .
\]
For $z=0$ use $h>.07925P+.08175$ here, which implies both
bounds for $P\le2.69$.
Compare with the two upper bounds in order, inserting $P=1+2T+d+\delta$
and dropping nonnegative multiples of $\delta$. This gives
\[
 T\ge\max\{.41-1.04d,\ .189-.073d\}.
\]
For $z=0$, $P>2.4$ the same bounds follow immediately from
$T\ge.7-d/2$. Use the first bound up to $d=.215$ and the second thereafter.
In particular $P>1.56$. With $v$ the chosen bound we have
\[
 R_*\ge F(d):=.7014v^2+(.1227+.0787d)v>C(d).
\]
Here $h\ge .1007(1+2v+d)+.022(1-d)$ also in the last case
since $h>.27$ and $1+2v+d\le2.232$. Up to $d=.034$ we have $F(d)>.145$ and $C(d)<.142$.
Thereafter $d(F(d)-1/32)$ is concave on each piece by expansion.
It exceeds the convex function $1/[256(1+2d)]$ at
$.034,.215,1$, testing both values at $.215$.

\subsection{The geometric mean of the areas}
Set
\[
 a(z)=\frac{u(1-2z)}2-\frac{Pz^2}{2u},\quad
 D_0=\frac W{2\sqrt Y},\quad w=W/Y,\quad
 a_1=\frac2{1+\sqrt{1-w}},\quad k=\frac{u}{1+u}.
\]
We claim
\begin{equation}\label{eq:area-cost}
 \sqrt{AB}\le\frac{I_1 A+J_1 B}{2\sqrt Y}\le a_1D_0,\qquad
 D_0\le a(h)+P\delta^2/(32u),\qquad f_2\ge k a(h)_+^2 .
\end{equation}
Indeed, for $m=(I_1A+J_1B)/(2Y)$ we have
$m\le w<1$ and $2m-m^2\le w$ by \eqref{eq:copy-error} and
the arithmetic-geometric mean inequality. Thus
$m\le1-\sqrt{1-w}=a_1w/2$.
For the second bound increase $\sqrt Y$ to $u$ in $D_0$,
using $h^2>\delta^2/16$.
For the third, take $x=p-h\ge0$. Then
\[
 a(h)=(u+1)x-Px^2/(2u),\qquad f_2=u(u+1)x^2-Px^3/3 ,
\]
so the difference is $Px^3(2/3-Px/(4u(u+1)))\ge0$.
When $h>p$ we have $a(h)<0$. 

\subsection{Two one-variable estimates}
The bounds we need on the score are
\begin{equation}\label{eq:f-min}
 f\ge\begin{cases}
 .013&1.56\le P\le2.4,\\
 (.049-.035y)y^2&2.4\le P\le3.45,\quad y=(3.1-P)_+ .
 \end{cases}
\end{equation}
For the first use log concavity of the positive factors and
the endpoints. For the second write $f=S(P)(1-\rho P)^2$, where
\[
 48S(P)=3P^2-2\rho P-4+2\rho/P+1/P^2 .
\]
This is convex. On $[2.4,3.1]$ use $1/\rho>3.1$ and the
tangent to $\rho^2 S$ at $2.8$, which exceeds $.049-.035y$
by substitution of $.32218535<\rho<.32218536$.

For the moving face use
\begin{equation}\label{eq:b-max}
 B_0+E\le
 \begin{cases}
 .00061-.0021d+.059d^2 & 0\le d\le.185,\\
 .00219+.0275(d-.185) & .185\le d<1 .
 \end{cases}
\end{equation}
Subtract $B_0$ from the applicable bound and call the result $R$.
Up to $.185$ take the entry $\xi=.05$ of $E$. Subtract this
entry from $R$ and multiply by its positive denominator.
Expanding gives more than
\[
 .000004+d(.00048-.0046d+.012d^2)+d^4(.01-.005d-.004d^2)>0 .
\]
On $[.185,.25]$ take $\xi=0$. This entry is decreasing, and at
$.185$ already less than $R$ by more than $.000005$.
Here $B_0''>0$, so $R'\ge R'(.25)>.00069$.
Above $.25$ we have $E=0$. Put $v=d-.60$ and expand to get
\[
 R\ge .000049-.000102\cdot.4+
 v^2(.0069-.0134\cdot.35-.0045\cdot.4^2)>0 .
\]

\subsection{The range \texorpdfstring{$P\le2.4$}{P at most 2.4}}

\paragraph{Paying for the two areas.}
Here $h\ge.104P+\delta/6$. Thus
\[
 D_0\le a(.104P)<.069,\qquad
 w\le 1-.208P-.104^2P^3/u^2<.25 .
\]
Use concavity and the tangents at $2.35$ and $1.94$, respectively.
The curvatures follow by writing $P=1+2u$.
The first bound absorbs the term $P\delta^2/(32u)$ of
\eqref{eq:area-cost}. Indeed $a'(x)\le-Px/u$, so the decrease of $a$
from $.104P$ to $.104P+\delta/6$ is at least $.104P^2\delta/(6u)$,
which exceeds $P\delta^2/(32u)$ because $\delta\le.072P$.
Consequently by \eqref{eq:area-cost},
\[
 X_0 AB\le1.451\cdot1.15\cdot.069^2<.008
\]
since $T-r\le u-.104P$ and $a_1^2\le4/(1+\sqrt{.75})^2$.
The two coefficients of $\delta^2,(d-\delta)^2$ in $g$
dominate $(.588P^2+2)/32,\ .104P(1-.104P)/4$. Thus $g\ge.025d^2$
by completing a square even at $P=1.56$. By \eqref{eq:b-max},
$B_0+E-.025d^2<.005$, whereas $f\ge.013$ by \eqref{eq:f-min}.
This proves \eqref{eq:wide} with $v=T+1$ and no saving.

\subsection{The range \texorpdfstring{$P\ge2.4$}{P at least 2.4}}
Use \eqref{eq:narrow} if $d<.185$, and \eqref{eq:wide} otherwise.
Take $v=.185$ up to $d=.65$ in the wide case and $v=T+1$ beyond.
In the narrow case $T\ge(.928P-1-d)/2>.5$.
For $.185\le d\le.65$ a positive saving
requires $T>t_0=.185+.375d$, so
\[
 R_*\ge t_0^2/2+.104(1+2t_0+d)t_0>C(d)+(d-.185)^2/(2d).
\]
The lower bound on $r$ follows also for $z=0$ since
$1+2t_0+d\le2.508$ and $h>.07925P+.08175$.
Take the tangent to the middle expression at $.55$ and compare
at both ends using the second entry of $C$ and convexity.

\paragraph{One upper bound for both costs.}
Put $n=\1[d<.185]$, $\lambda=n(3/16-d/2)/24$. Keep
$y=(3.1-P)_+\le.7$ and write
\[
 e=(d-.185)_+,\quad m=.023+.052y+.071e,\qquad
 U=m-\delta/4,\qquad D_1=D_0+.06n\delta .
\]
We first show
\begin{equation}\label{eq:m-cost}
 0\le D_1\le U,\qquad
 f_2\ge kD_1^2-.01\delta^2-.004n\delta .
\end{equation}
For $z=0$ take the tangent to $a(.07925P+.08175)$ at $3.1$.
For $z>0$ the height bound gives $h\ge b+.21\delta$, where
$b=.0985P+.031(.815-e)$. Take the tangent to $a(b)$ at $2.79$
with $e=0$. Both functions are concave by $P/(2u)=1+1/(P-1)$,
and both tangents are below $.023+.052y$, checking
$P=2.4,3.1,3.45$. Lowering $b$ costs at most $.071e$, since
$1.5\le u+Pb/u\le2.26$, with lower bound $1.59$ in the narrow
case. These follow at the endpoints since the middle function
increases in $P$. Increasing $b$ by $.21\delta$ then saves
at least
\[
 [.21(u+Pb/u)-.01]\delta ,
\]
including the correction in \eqref{eq:area-cost}, since
$(1/16-.21^2)P\delta/(2u)<.01$. This proves $D_1\le U$.
For the second bound use $(x-y)_+^2\ge x^2-2xy$ for $x,y\ge0$
with $x=D_1$ and $y=P\delta^2/(32u)+.06n\delta$.
Indeed $k<.551$, $P/(u+1)<1.56$, and $D_1\le.0594$ in the
narrow case. In the wide case with $z>0$, $D_1=D_0\le
a(.104P)<.069$ by the tangent at $2.4$.

Set $X=u+.8$, $w'=P-3$ and $l=.099P+.012$.
In both cases $h\ge l+\delta/6$, so $h^2-\delta^2/4\ge l^2$.
The tangents at $3$ and the chord for $k$ give
\begin{align*}
 w&\le1-2l-Pl^2/u^2\le.096-.19w'=:w_1,\\
 \chi&\le1-l^2/(1-l)^2\le.801-.185w',\qquad
 k\ge.489+.132w'.
\end{align*}
For concavity in the first line expand $Pl^2/u^2$ in powers
of $u$ from $-2$ to $1$, with positive coefficients.
By convexity on $[0,.21]$, $a_1^2\le1+.61w_1$ and
$a_1\le1+.30w_1$. Consequently
\[
 a_1^2X-k\le1.5,\qquad a_1\chi(2u+p)\le2.1 .
\]
Indeed the resulting polynomial bounds increase up to $w'=.45$,
using $p\le1/3+w'/18$.

In the narrow case set $A'=A\sqrt{T/J}$, $B'=B\sqrt{J/T}$.
Since $T>.5$, in either order \eqref{eq:area-cost} gives
\[
 A'+B'\le 2a_1D_0\sqrt{Y/(TJ)}
 \le2a_1D_0(1+\delta/(2T))\le2a_1D_1.
\]
Also $(q+J)\sqrt{T/J}\le T+J+r=2u+h-\delta/2\le2u+p$
since $h-.02\delta\le p$ by \eqref{eq:three-factors}.
Denote by $\mathcal C$ the right side of the applicable
inequality \eqref{eq:wide} or \eqref{eq:narrow}.
Since $(T+.8+d)T/J\le T+.8\le X$ and $X_0\le X$,
completion of a square in $B'$ gives
\[
 \mathcal C\le X\left(a_1D_1+\frac{\chi\lambda(2u+p)}{2X}\right)^2.
\]
This holds also in the wide case directly by \eqref{eq:area-cost}.
Since $X\ge1.5$ and $2.1^2/6+1.025/4<1$, \eqref{eq:m-cost} yields
\begin{equation}\label{eq:onecost}
 \mathcal C-f_2+(T-.2)_+\lambda^2/4
 \le 1.5U^2+2.1\lambda U+\lambda^2+.01\delta^2+.004n\delta .
\end{equation}

\paragraph{The remaining signs.}
By \eqref{eq:f-min} we have $f\ge.0245y^2$ and
\[
 f\ge F=.0175y^2+.00525y-.000245
\]
since $(.049-.035y)y^2-F=.035(.7-y)(y-.1)^2$.
Also
\[
 g\ge.168\delta^2+(.054-.011y+\delta/8)(d-\delta)^2 .
\]
Indeed $\delta^2$ has coefficient at least
$(.588P^2+2)/32$, and $h\ge l\ge.3189-.099y$ gives
$h(1-h)/4\ge.054-.011y$ by concavity and the endpoints.
In particular $g\ge.036 d^2$ by completing a square.

Write $T_0=1.05-(y+d)/2$, $R_0=T_0^2/2+(.327-.095y)T_0$.
In the narrow case $h\ge.327-.095y+.2\delta$ by the two height
bounds. As $T\ge T_0-\delta/2$, substitution gives
\[
 R_*\ge R_0-.1\delta
\]
since $.2\cdot.6075-.327/2-.225\cdot.25>-.1$.
Set $j=\1[d\le.65]$ temporarily and
$L_0=j(T_0-.185-.095n-3d/8)d^2/16$.
The saving used in each range is at least $L_0-j\delta d^2/32$.
Let $B_*$ denote the applicable bound in \eqref{eq:b-max}.
On subtracting \eqref{eq:onecost}, the remaining difference
is bounded below by the following polynomial plus terms in $\delta$,
\begin{align*}
 G={}&F+(.054-.011y)d^2+L_0-B_*-1.5m^2\\
    &+\lambda[R_0-U_*(d)-2.1m-\lambda].
\end{align*}
For the factor of $\delta/8$ in $g$ alone use
$(d-\delta)^2\ge .6(d-\delta)-.09$.
Then the coefficient of $\delta^2$ is at least
$.168-.01-.09375+.0463-.075>.0355$.
Dropping positive multiples of $y$, the linear coefficient is at least
\[
 .75(.023+.071e)-.004n+.425\lambda-.108d
       +(.6d-.09)/8-jd^2/32>-.0039 ,
\]
by concavity and the endpoints on each range. Hence the terms
in $\delta$ together exceed $-.00011$.

It remains to check $G>.00011$.
\begin{itemize}
\item For $d<.185$, put $v=d-.12$, $x=y-.12$. Expanding and
using $v\le.065$ in $v^3,vx^2$ and $x\le.58$ in $xv^2$ gives
\[
 G>.000117-.000081|v|-.000078|x|+.0104v^2+.014x^2-.009|xv| .
\]
Use $2|xv|\le x^2+v^2$ and complete two squares.
\item For $.185\le d\le.65$ put $v=d-.185$.
Use $v\le.465$ in $v^3,yv^2$ and drop positive linear terms to get
\[
 G>.000123+.0447v^2+.0134y^2-.0464vy .
\]
The quadratic form is positive definite.
\item For $d>.65$, expand in $d-.65$. The linear and
quadratic coefficients are $.030768805-.025376y$ and
$.0464385-.011y$, both positive. The constant exceeds
$.00288-.00814y+.01344y^2>.0016$.
\end{itemize}
This proves Lemma~\ref{lem:scalar}.

\clearpage
\section{Relation to the Lean proof}\label{sec:concordance}
\begingroup\small
The formal proof~\cite{formal} at revision \nolinkurl{23d8240} proves
Theorem~\ref{main} independently. The following names locate related
statements in its \nolinkurl{Formal} directory. The enlarged maximization in Section~\ref{sec:strips}, the cost
of copying an interval and the joint scalar comparison in this paper
have separate written proofs. No part of the argument requires a
computer.

\paragraph{Model and construction.}
In \nolinkurl{Flin.lean}, \nolinkurl{Distributed2Coloring.ClassicalAlgorithm.pStar}
takes the infimum over all measurable algorithms. In \nolinkurl{Bridge.lean},
\nolinkurl{Colouring.flin_scores} and \nolinkurl{Colouring.flin_optimum}
identify the range and the infimum with those for Boolean rules
measurable in the completion, after conversion to extended nonnegative
reals. In \nolinkurl{Tree.lean}, \nolinkurl{tree_probability} and
\nolinkurl{treeValue_eq} give the value of the explicit rule. The
formal convention orders the removed blocks at the upper end and
uses a strict maximum on the continuous part of each layer.

\paragraph{Optimizers and prices.}
In \nolinkurl{Selection.lean}, \nolinkurl{selection} chooses the least
mean among all optima. At tilt $2-2\tau$ the quantity minimized
on the unit interval is $\tau-2S_\tau$. Thus \nolinkurl{selected_exists}
in \nolinkurl{Zero.lean} uses zero tilt at price one.
The formal argument introduces a separately oriented optimizer
at the largest contact price via \nolinkurl{onset_exists} in \nolinkurl{ContactData.lean}.
Here the enlarged problem treats both zero and positive gaps
without a separate optimization over contact prices. For the formal route see \nolinkurl{quartic} and \nolinkurl{supporting} in \nolinkurl{Envelope.lean},
\nolinkurl{minimum_binary} in \nolinkurl{TreeBinary.lean} and
\nolinkurl{binary_root} in \nolinkurl{BinaryRoot.lean}.

\paragraph{The two comparisons.}
The pair trial and deletion correspond to \nolinkurl{ordered_response} in
\nolinkurl{TreeOrdered.lean} and \nolinkurl{pair_deletion} in
\nolinkurl{DeleteLaw.lean}. Compare \nolinkurl{Selected.equal_binary}
in \nolinkurl{DeleteEqual.lean}. For unequal cuts Lean uses the records
\nolinkurl{Endpoint} and \nolinkurl{Frame} in \nolinkurl{TreeEndpoints.lean}
and \nolinkurl{StrictResidualFrame.lean}. Its \nolinkurl{transport_at}
in \nolinkurl{TreeTransportFinal.lean} normalizes the reflected interval
to length one, with initial length $c/s$ and price $1-c/s$.
It excludes a residual configuration by \nolinkurl{frame_excluded}
in \nolinkurl{TreeExact.lean}. The contact implication in
\nolinkurl{exact_iff_binary} in \nolinkurl{FinalReduction.lean} uses
\nolinkurl{contact_of_cover} in \nolinkurl{TreeContactProjection.lean}
and \nolinkurl{Onset.of_absorption} in \nolinkurl{DiagonalFinal.lean}.

\paragraph{Conclusion.}
The roots are specified by \nolinkurl{Colouring.Parameters} in
\nolinkurl{Target.lean}. See \nolinkurl{Colouring.pStar_exact} for the value
in \nolinkurl{TreeExact.lean}, with attainment and comparison against
every algorithm in \nolinkurl{Colouring.Tree.tree_optimal} in
\nolinkurl{TreeAttainment.lean}.

\par\endgroup

\end{document}